\pdfoutput=1 
\documentclass[letterpaper,twocolumn,10pt]{article}
\PassOptionsToPackage{hyphens}{url} 
\usepackage{usenix-2020-09}
\usepackage{booktabs}
\usepackage{amsmath}

\usepackage{tikz}
\usetikzlibrary{arrows.meta}
\usepackage{tcolorbox} 

\newcommand{\V}[1]{\ifcsname v@#1\endcsname\csname v@#1\endcsname\else\textbf{??#1??}\fi}
\expandafter\def\csname v@rows.all\endcsname{45}
\expandafter\def\csname v@rows.core\endcsname{29}
\expandafter\def\csname v@rows.wider\endcsname{16}
\expandafter\def\csname v@rows.family\endcsname{41}
\expandafter\def\csname v@rows.nolate\endcsname{43}
\expandafter\def\csname v@cells.all\endcsname{585}
\expandafter\def\csname v@n.F1.code\endcsname{8}
\expandafter\def\csname v@n.F1.model\endcsname{15}
\expandafter\def\csname v@n.F1.none\endcsname{5}
\expandafter\def\csname v@n.F1.oracle\endcsname{1}
\expandafter\def\csname v@n.F1.reviewer\endcsname{5}
\expandafter\def\csname v@n.F1.validator\endcsname{11}
\expandafter\def\csname v@n.F1t.code\endcsname{20}
\expandafter\def\csname v@n.F1t.n/a\endcsname{20}
\expandafter\def\csname v@n.F1t.operator\endcsname{1}
\expandafter\def\csname v@n.F1t.prompt\endcsname{4}
\expandafter\def\csname v@n.F2a.any\endcsname{8}
\expandafter\def\csname v@n.F2a.control\endcsname{2}
\expandafter\def\csname v@n.F2a.independent\endcsname{2}
\expandafter\def\csname v@n.F2a.repeat\endcsname{1}
\expandafter\def\csname v@n.F2a.single\endcsname{32}
\expandafter\def\csname v@n.F2b.any\endcsname{39}
\expandafter\def\csname v@n.F2b.control\endcsname{0}
\expandafter\def\csname v@n.F2b.independent\endcsname{1}
\expandafter\def\csname v@n.F2b.repeat\endcsname{0}
\expandafter\def\csname v@n.F2b.single\endcsname{5}
\expandafter\def\csname v@n.F3.n/a\endcsname{20}
\expandafter\def\csname v@n.F3.off\endcsname{1}
\expandafter\def\csname v@n.F3.on\endcsname{24}
\expandafter\def\csname v@n.F4.code\endcsname{2}
\expandafter\def\csname v@n.F4.n/a\endcsname{16}
\expandafter\def\csname v@n.F4.none\endcsname{20}
\expandafter\def\csname v@n.F4.prompt\endcsname{7}
\expandafter\def\csname v@n.F5.0\endcsname{1}
\expandafter\def\csname v@n.F5.1\endcsname{10}
\expandafter\def\csname v@n.F5.10\endcsname{1}
\expandafter\def\csname v@n.F5.2\endcsname{5}
\expandafter\def\csname v@n.F5.3\endcsname{2}
\expandafter\def\csname v@n.F5.4\endcsname{1}
\expandafter\def\csname v@n.F5.8\endcsname{1}
\expandafter\def\csname v@n.F5.9\endcsname{1}
\expandafter\def\csname v@n.F5.unbounded\endcsname{7}
\expandafter\def\csname v@n.F5.unstated\endcsname{16}
\expandafter\def\csname v@n.D1.absent\endcsname{28}
\expandafter\def\csname v@n.D1.check\endcsname{1}
\expandafter\def\csname v@n.D1.doc\endcsname{3}
\expandafter\def\csname v@n.D1.mention\endcsname{6}
\expandafter\def\csname v@n.D1.react\endcsname{7}
\expandafter\def\csname v@n.D2.control\endcsname{12}
\expandafter\def\csname v@n.D2.none\endcsname{33}
\expandafter\def\csname v@n.D2.posthoc\endcsname{0}
\expandafter\def\csname v@n.D2.tool\endcsname{0}
\expandafter\def\csname v@n.D3.auto-tried\endcsname{15}
\expandafter\def\csname v@n.D3.gated\endcsname{1}
\expandafter\def\csname v@n.D3.ignored\endcsname{0}
\expandafter\def\csname v@n.D3.stored\endcsname{1}
\expandafter\def\csname v@n.D3.to-model\endcsname{28}
\expandafter\def\csname v@n.D4.budget\endcsname{29}
\expandafter\def\csname v@n.D4.detect\endcsname{14}
\expandafter\def\csname v@n.D4.none\endcsname{2}
\expandafter\def\csname v@n.T1.filtered\endcsname{4}
\expandafter\def\csname v@n.T1.raw\endcsname{28}
\expandafter\def\csname v@n.T1.sentence\endcsname{6}
\expandafter\def\csname v@n.T1.wrapped\endcsname{7}
\expandafter\def\csname v@n.S1.code-default\endcsname{23}
\expandafter\def\csname v@n.S1.code-optional\endcsname{9}
\expandafter\def\csname v@n.S1.none\endcsname{8}
\expandafter\def\csname v@n.S1.prompt\endcsname{5}
\expandafter\def\csname v@core.F1.code\endcsname{5}
\expandafter\def\csname v@core.F1.model\endcsname{10}
\expandafter\def\csname v@core.F1.none\endcsname{2}
\expandafter\def\csname v@core.F1.oracle\endcsname{1}
\expandafter\def\csname v@core.F1.reviewer\endcsname{2}
\expandafter\def\csname v@core.F1.validator\endcsname{9}
\expandafter\def\csname v@core.F1t.code\endcsname{13}
\expandafter\def\csname v@core.F1t.n/a\endcsname{12}
\expandafter\def\csname v@core.F1t.operator\endcsname{1}
\expandafter\def\csname v@core.F1t.prompt\endcsname{3}
\expandafter\def\csname v@core.F2a.any\endcsname{6}
\expandafter\def\csname v@core.F2a.control\endcsname{2}
\expandafter\def\csname v@core.F2a.independent\endcsname{2}
\expandafter\def\csname v@core.F2a.repeat\endcsname{0}
\expandafter\def\csname v@core.F2a.single\endcsname{19}
\expandafter\def\csname v@core.F2b.any\endcsname{26}
\expandafter\def\csname v@core.F2b.control\endcsname{0}
\expandafter\def\csname v@core.F2b.independent\endcsname{0}
\expandafter\def\csname v@core.F2b.repeat\endcsname{0}
\expandafter\def\csname v@core.F2b.single\endcsname{3}
\expandafter\def\csname v@core.F3.n/a\endcsname{12}
\expandafter\def\csname v@core.F3.off\endcsname{1}
\expandafter\def\csname v@core.F3.on\endcsname{16}
\expandafter\def\csname v@core.F4.code\endcsname{1}
\expandafter\def\csname v@core.F4.n/a\endcsname{8}
\expandafter\def\csname v@core.F4.none\endcsname{15}
\expandafter\def\csname v@core.F4.prompt\endcsname{5}
\expandafter\def\csname v@core.F5.0\endcsname{1}
\expandafter\def\csname v@core.F5.1\endcsname{9}
\expandafter\def\csname v@core.F5.10\endcsname{1}
\expandafter\def\csname v@core.F5.2\endcsname{4}
\expandafter\def\csname v@core.F5.3\endcsname{1}
\expandafter\def\csname v@core.F5.8\endcsname{1}
\expandafter\def\csname v@core.F5.9\endcsname{1}
\expandafter\def\csname v@core.F5.unbounded\endcsname{4}
\expandafter\def\csname v@core.F5.unstated\endcsname{7}
\expandafter\def\csname v@core.D1.absent\endcsname{16}
\expandafter\def\csname v@core.D1.check\endcsname{0}
\expandafter\def\csname v@core.D1.doc\endcsname{3}
\expandafter\def\csname v@core.D1.mention\endcsname{5}
\expandafter\def\csname v@core.D1.react\endcsname{5}
\expandafter\def\csname v@core.D2.control\endcsname{9}
\expandafter\def\csname v@core.D2.none\endcsname{20}
\expandafter\def\csname v@core.D2.posthoc\endcsname{0}
\expandafter\def\csname v@core.D2.tool\endcsname{0}
\expandafter\def\csname v@core.D3.auto-tried\endcsname{8}
\expandafter\def\csname v@core.D3.gated\endcsname{1}
\expandafter\def\csname v@core.D3.ignored\endcsname{0}
\expandafter\def\csname v@core.D3.stored\endcsname{1}
\expandafter\def\csname v@core.D3.to-model\endcsname{19}
\expandafter\def\csname v@core.D4.budget\endcsname{20}
\expandafter\def\csname v@core.D4.detect\endcsname{9}
\expandafter\def\csname v@core.D4.none\endcsname{0}
\expandafter\def\csname v@core.T1.filtered\endcsname{4}
\expandafter\def\csname v@core.T1.raw\endcsname{17}
\expandafter\def\csname v@core.T1.sentence\endcsname{3}
\expandafter\def\csname v@core.T1.wrapped\endcsname{5}
\expandafter\def\csname v@core.S1.code-default\endcsname{13}
\expandafter\def\csname v@core.S1.code-optional\endcsname{7}
\expandafter\def\csname v@core.S1.none\endcsname{6}
\expandafter\def\csname v@core.S1.prompt\endcsname{3}
\expandafter\def\csname v@wider.F1.code\endcsname{3}
\expandafter\def\csname v@wider.F1.model\endcsname{5}
\expandafter\def\csname v@wider.F1.none\endcsname{3}
\expandafter\def\csname v@wider.F1.oracle\endcsname{0}
\expandafter\def\csname v@wider.F1.reviewer\endcsname{3}
\expandafter\def\csname v@wider.F1.validator\endcsname{2}
\expandafter\def\csname v@wider.F1t.code\endcsname{7}
\expandafter\def\csname v@wider.F1t.n/a\endcsname{8}
\expandafter\def\csname v@wider.F1t.operator\endcsname{0}
\expandafter\def\csname v@wider.F1t.prompt\endcsname{1}
\expandafter\def\csname v@wider.F2a.any\endcsname{2}
\expandafter\def\csname v@wider.F2a.control\endcsname{0}
\expandafter\def\csname v@wider.F2a.independent\endcsname{0}
\expandafter\def\csname v@wider.F2a.repeat\endcsname{1}
\expandafter\def\csname v@wider.F2a.single\endcsname{13}
\expandafter\def\csname v@wider.F2b.any\endcsname{13}
\expandafter\def\csname v@wider.F2b.control\endcsname{0}
\expandafter\def\csname v@wider.F2b.independent\endcsname{1}
\expandafter\def\csname v@wider.F2b.repeat\endcsname{0}
\expandafter\def\csname v@wider.F2b.single\endcsname{2}
\expandafter\def\csname v@wider.F3.n/a\endcsname{8}
\expandafter\def\csname v@wider.F3.off\endcsname{0}
\expandafter\def\csname v@wider.F3.on\endcsname{8}
\expandafter\def\csname v@wider.F4.code\endcsname{1}
\expandafter\def\csname v@wider.F4.n/a\endcsname{8}
\expandafter\def\csname v@wider.F4.none\endcsname{5}
\expandafter\def\csname v@wider.F4.prompt\endcsname{2}
\expandafter\def\csname v@wider.F5.1\endcsname{1}
\expandafter\def\csname v@wider.F5.2\endcsname{1}
\expandafter\def\csname v@wider.F5.3\endcsname{1}
\expandafter\def\csname v@wider.F5.4\endcsname{1}
\expandafter\def\csname v@wider.F5.unbounded\endcsname{3}
\expandafter\def\csname v@wider.F5.unstated\endcsname{9}
\expandafter\def\csname v@wider.D1.absent\endcsname{12}
\expandafter\def\csname v@wider.D1.check\endcsname{1}
\expandafter\def\csname v@wider.D1.doc\endcsname{0}
\expandafter\def\csname v@wider.D1.mention\endcsname{1}
\expandafter\def\csname v@wider.D1.react\endcsname{2}
\expandafter\def\csname v@wider.D2.control\endcsname{3}
\expandafter\def\csname v@wider.D2.none\endcsname{13}
\expandafter\def\csname v@wider.D2.posthoc\endcsname{0}
\expandafter\def\csname v@wider.D2.tool\endcsname{0}
\expandafter\def\csname v@wider.D3.auto-tried\endcsname{7}
\expandafter\def\csname v@wider.D3.gated\endcsname{0}
\expandafter\def\csname v@wider.D3.ignored\endcsname{0}
\expandafter\def\csname v@wider.D3.stored\endcsname{0}
\expandafter\def\csname v@wider.D3.to-model\endcsname{9}
\expandafter\def\csname v@wider.D4.budget\endcsname{9}
\expandafter\def\csname v@wider.D4.detect\endcsname{5}
\expandafter\def\csname v@wider.D4.none\endcsname{2}
\expandafter\def\csname v@wider.T1.filtered\endcsname{0}
\expandafter\def\csname v@wider.T1.raw\endcsname{11}
\expandafter\def\csname v@wider.T1.sentence\endcsname{3}
\expandafter\def\csname v@wider.T1.wrapped\endcsname{2}
\expandafter\def\csname v@wider.S1.code-default\endcsname{10}
\expandafter\def\csname v@wider.S1.code-optional\endcsname{2}
\expandafter\def\csname v@wider.S1.none\endcsname{2}
\expandafter\def\csname v@wider.S1.prompt\endcsname{2}
\expandafter\def\csname v@fam.F1.code\endcsname{8}
\expandafter\def\csname v@fam.F1.model\endcsname{12}
\expandafter\def\csname v@fam.F1.none\endcsname{5}
\expandafter\def\csname v@fam.F1.oracle\endcsname{1}
\expandafter\def\csname v@fam.F1.reviewer\endcsname{5}
\expandafter\def\csname v@fam.F1.validator\endcsname{10}
\expandafter\def\csname v@fam.F1t.code\endcsname{19}
\expandafter\def\csname v@fam.F1t.n/a\endcsname{17}
\expandafter\def\csname v@fam.F1t.operator\endcsname{1}
\expandafter\def\csname v@fam.F1t.prompt\endcsname{4}
\expandafter\def\csname v@fam.F2a.any\endcsname{8}
\expandafter\def\csname v@fam.F2a.control\endcsname{2}
\expandafter\def\csname v@fam.F2a.independent\endcsname{2}
\expandafter\def\csname v@fam.F2a.repeat\endcsname{1}
\expandafter\def\csname v@fam.F2a.single\endcsname{28}
\expandafter\def\csname v@fam.F2b.any\endcsname{35}
\expandafter\def\csname v@fam.F2b.control\endcsname{0}
\expandafter\def\csname v@fam.F2b.independent\endcsname{1}
\expandafter\def\csname v@fam.F2b.repeat\endcsname{0}
\expandafter\def\csname v@fam.F2b.single\endcsname{5}
\expandafter\def\csname v@fam.F3.n/a\endcsname{17}
\expandafter\def\csname v@fam.F3.off\endcsname{1}
\expandafter\def\csname v@fam.F3.on\endcsname{23}
\expandafter\def\csname v@fam.F4.code\endcsname{2}
\expandafter\def\csname v@fam.F4.n/a\endcsname{16}
\expandafter\def\csname v@fam.F4.none\endcsname{16}
\expandafter\def\csname v@fam.F4.prompt\endcsname{7}
\expandafter\def\csname v@fam.F5.0\endcsname{1}
\expandafter\def\csname v@fam.F5.1\endcsname{6}
\expandafter\def\csname v@fam.F5.10\endcsname{1}
\expandafter\def\csname v@fam.F5.2\endcsname{5}
\expandafter\def\csname v@fam.F5.3\endcsname{2}
\expandafter\def\csname v@fam.F5.4\endcsname{1}
\expandafter\def\csname v@fam.F5.8\endcsname{1}
\expandafter\def\csname v@fam.F5.9\endcsname{1}
\expandafter\def\csname v@fam.F5.unbounded\endcsname{7}
\expandafter\def\csname v@fam.F5.unstated\endcsname{16}
\expandafter\def\csname v@fam.D1.absent\endcsname{26}
\expandafter\def\csname v@fam.D1.check\endcsname{1}
\expandafter\def\csname v@fam.D1.doc\endcsname{2}
\expandafter\def\csname v@fam.D1.mention\endcsname{6}
\expandafter\def\csname v@fam.D1.react\endcsname{6}
\expandafter\def\csname v@fam.D2.control\endcsname{11}
\expandafter\def\csname v@fam.D2.none\endcsname{30}
\expandafter\def\csname v@fam.D2.posthoc\endcsname{0}
\expandafter\def\csname v@fam.D2.tool\endcsname{0}
\expandafter\def\csname v@fam.D3.auto-tried\endcsname{14}
\expandafter\def\csname v@fam.D3.gated\endcsname{1}
\expandafter\def\csname v@fam.D3.ignored\endcsname{0}
\expandafter\def\csname v@fam.D3.stored\endcsname{1}
\expandafter\def\csname v@fam.D3.to-model\endcsname{25}
\expandafter\def\csname v@fam.D4.budget\endcsname{26}
\expandafter\def\csname v@fam.D4.detect\endcsname{13}
\expandafter\def\csname v@fam.D4.none\endcsname{2}
\expandafter\def\csname v@fam.T1.filtered\endcsname{3}
\expandafter\def\csname v@fam.T1.raw\endcsname{26}
\expandafter\def\csname v@fam.T1.sentence\endcsname{5}
\expandafter\def\csname v@fam.T1.wrapped\endcsname{7}
\expandafter\def\csname v@fam.S1.code-default\endcsname{21}
\expandafter\def\csname v@fam.S1.code-optional\endcsname{7}
\expandafter\def\csname v@fam.S1.none\endcsname{8}
\expandafter\def\csname v@fam.S1.prompt\endcsname{5}
\expandafter\def\csname v@agreed.F1.rows\endcsname{37}
\expandafter\def\csname v@agreed.F1.code\endcsname{6}
\expandafter\def\csname v@agreed.F1.model\endcsname{12}
\expandafter\def\csname v@agreed.F1.none\endcsname{4}
\expandafter\def\csname v@agreed.F1.oracle\endcsname{1}
\expandafter\def\csname v@agreed.F1.reviewer\endcsname{4}
\expandafter\def\csname v@agreed.F1.validator\endcsname{10}
\expandafter\def\csname v@agreed.F1t.rows\endcsname{41}
\expandafter\def\csname v@agreed.F1t.code\endcsname{20}
\expandafter\def\csname v@agreed.F1t.n/a\endcsname{18}
\expandafter\def\csname v@agreed.F1t.operator\endcsname{0}
\expandafter\def\csname v@agreed.F1t.prompt\endcsname{3}
\expandafter\def\csname v@agreed.F2a.rows\endcsname{36}
\expandafter\def\csname v@agreed.F2a.any\endcsname{6}
\expandafter\def\csname v@agreed.F2a.control\endcsname{2}
\expandafter\def\csname v@agreed.F2a.independent\endcsname{0}
\expandafter\def\csname v@agreed.F2a.repeat\endcsname{1}
\expandafter\def\csname v@agreed.F2a.single\endcsname{27}
\expandafter\def\csname v@agreed.F2b.rows\endcsname{39}
\expandafter\def\csname v@agreed.F2b.any\endcsname{34}
\expandafter\def\csname v@agreed.F2b.control\endcsname{0}
\expandafter\def\csname v@agreed.F2b.independent\endcsname{0}
\expandafter\def\csname v@agreed.F2b.repeat\endcsname{0}
\expandafter\def\csname v@agreed.F2b.single\endcsname{5}
\expandafter\def\csname v@agreed.F3.rows\endcsname{42}
\expandafter\def\csname v@agreed.F3.n/a\endcsname{18}
\expandafter\def\csname v@agreed.F3.off\endcsname{1}
\expandafter\def\csname v@agreed.F3.on\endcsname{23}
\expandafter\def\csname v@agreed.F4.rows\endcsname{35}
\expandafter\def\csname v@agreed.F4.code\endcsname{2}
\expandafter\def\csname v@agreed.F4.n/a\endcsname{13}
\expandafter\def\csname v@agreed.F4.none\endcsname{17}
\expandafter\def\csname v@agreed.F4.prompt\endcsname{3}
\expandafter\def\csname v@agreed.F5.rows\endcsname{32}
\expandafter\def\csname v@agreed.F5.0\endcsname{1}
\expandafter\def\csname v@agreed.F5.1\endcsname{7}
\expandafter\def\csname v@agreed.F5.10\endcsname{1}
\expandafter\def\csname v@agreed.F5.2\endcsname{2}
\expandafter\def\csname v@agreed.F5.3\endcsname{2}
\expandafter\def\csname v@agreed.F5.unbounded\endcsname{5}
\expandafter\def\csname v@agreed.F5.unstated\endcsname{14}
\expandafter\def\csname v@agreed.D1.rows\endcsname{35}
\expandafter\def\csname v@agreed.D1.absent\endcsname{25}
\expandafter\def\csname v@agreed.D1.check\endcsname{0}
\expandafter\def\csname v@agreed.D1.doc\endcsname{2}
\expandafter\def\csname v@agreed.D1.mention\endcsname{5}
\expandafter\def\csname v@agreed.D1.react\endcsname{3}
\expandafter\def\csname v@agreed.D2.rows\endcsname{41}
\expandafter\def\csname v@agreed.D2.control\endcsname{9}
\expandafter\def\csname v@agreed.D2.none\endcsname{32}
\expandafter\def\csname v@agreed.D2.posthoc\endcsname{0}
\expandafter\def\csname v@agreed.D2.tool\endcsname{0}
\expandafter\def\csname v@agreed.D3.rows\endcsname{37}
\expandafter\def\csname v@agreed.D3.auto-tried\endcsname{10}
\expandafter\def\csname v@agreed.D3.gated\endcsname{0}
\expandafter\def\csname v@agreed.D3.ignored\endcsname{0}
\expandafter\def\csname v@agreed.D3.stored\endcsname{1}
\expandafter\def\csname v@agreed.D3.to-model\endcsname{26}
\expandafter\def\csname v@agreed.D4.rows\endcsname{36}
\expandafter\def\csname v@agreed.D4.budget\endcsname{28}
\expandafter\def\csname v@agreed.D4.detect\endcsname{8}
\expandafter\def\csname v@agreed.D4.none\endcsname{0}
\expandafter\def\csname v@agreed.T1.rows\endcsname{40}
\expandafter\def\csname v@agreed.T1.filtered\endcsname{4}
\expandafter\def\csname v@agreed.T1.raw\endcsname{26}
\expandafter\def\csname v@agreed.T1.sentence\endcsname{5}
\expandafter\def\csname v@agreed.T1.wrapped\endcsname{5}
\expandafter\def\csname v@agreed.S1.rows\endcsname{43}
\expandafter\def\csname v@agreed.S1.code-default\endcsname{22}
\expandafter\def\csname v@agreed.S1.code-optional\endcsname{8}
\expandafter\def\csname v@agreed.S1.none\endcsname{8}
\expandafter\def\csname v@agreed.S1.prompt\endcsname{5}
\expandafter\def\csname v@d1.nothing.settled\endcsname{31}
\expandafter\def\csname v@d1.nothing.samevalue\endcsname{27}
\expandafter\def\csname v@d1.nothing.agreed\endcsname{29}
\expandafter\def\csname v@d1.nothing.agreed.family\endcsname{26}
\expandafter\def\csname v@d1.nothing.agreed.doc\endcsname{3}
\expandafter\def\csname v@d1.nothing.agreed.nolate\endcsname{28}
\expandafter\def\csname v@d1.nothing.family\endcsname{28}
\expandafter\def\csname v@d1.nothing.nolate\endcsname{30}
\expandafter\def\csname v@d1.mention\endcsname{6}
\expandafter\def\csname v@d1.acts\endcsname{8}
\expandafter\def\csname v@d1.acts.on\endcsname{4}
\expandafter\def\csname v@d1.acts.on.code\endcsname{2}
\expandafter\def\csname v@d1.acts.on.prompt\endcsname{2}
\expandafter\def\csname v@d1.acts.off\endcsname{4}
\expandafter\def\csname v@d1.acts.on.codecheck\endcsname{3}
\expandafter\def\csname v@d1.acts.on.promptonly\endcsname{1}
\expandafter\def\csname v@gap.asked\endcsname{37}
\expandafter\def\csname v@gap.asked.unenforced\endcsname{32}
\expandafter\def\csname v@gap.enforced.more\endcsname{6}
\expandafter\def\csname v@f1.self\endcsname{20}
\expandafter\def\csname v@f1.separate\endcsname{25}
\expandafter\def\csname v@f1.separate.forced\endcsname{20}
\expandafter\def\csname v@f1.separate.retest\endcsname{12}
\expandafter\def\csname v@chain.any.nobase\endcsname{28}
\expandafter\def\csname v@chain.any.nobase.nothing\endcsname{23}
\expandafter\def\csname v@chain.all.four\endcsname{15}
\expandafter\def\csname v@x.any.any\endcsname{7}
\expandafter\def\csname v@x.any.single\endcsname{1}
\expandafter\def\csname v@x.control.any\endcsname{1}
\expandafter\def\csname v@x.control.single\endcsname{1}
\expandafter\def\csname v@x.independent.any\endcsname{2}
\expandafter\def\csname v@x.repeat.any\endcsname{1}
\expandafter\def\csname v@x.single.any\endcsname{28}
\expandafter\def\csname v@x.single.independent\endcsname{1}
\expandafter\def\csname v@x.single.single\endcsname{3}
\expandafter\def\csname v@d2.control.code\endcsname{7}
\expandafter\def\csname v@d2.control.prompt\endcsname{5}
\expandafter\def\csname v@d1.acts.d2control\endcsname{5}
\expandafter\def\csname v@d1.any\endcsname{14}
\expandafter\def\csname v@f1.self.agreed\endcsname{16}
\expandafter\def\csname v@f2a.more\endcsname{5}
\expandafter\def\csname v@f4.has\endcsname{29}
\expandafter\def\csname v@s1.nocode\endcsname{22}
\expandafter\def\csname v@chain.rest\endcsname{8}
\expandafter\def\csname v@chain.four.none\endcsname{5}
\expandafter\def\csname v@chain.four.model\endcsname{10}
\expandafter\def\csname v@basis.quote\endcsname{477}
\expandafter\def\csname v@basis.search\endcsname{60}
\expandafter\def\csname v@basis.na\endcsname{18}
\expandafter\def\csname v@basis.reader\endcsname{30}
\expandafter\def\csname v@def.D1.code\endcsname{3}
\expandafter\def\csname v@def.D1.soft\endcsname{11}
\expandafter\def\csname v@def.D1.none\endcsname{31}
\expandafter\def\csname v@def.D2.code\endcsname{7}
\expandafter\def\csname v@def.D2.soft\endcsname{5}
\expandafter\def\csname v@def.D2.none\endcsname{33}
\expandafter\def\csname v@def.D3.code\endcsname{2}
\expandafter\def\csname v@def.D3.soft\endcsname{28}
\expandafter\def\csname v@def.D3.none\endcsname{15}
\expandafter\def\csname v@def.F2.code\endcsname{6}
\expandafter\def\csname v@def.F2.soft\endcsname{32}
\expandafter\def\csname v@def.F2.none\endcsname{7}
\expandafter\def\csname v@def.F1.code\endcsname{20}
\expandafter\def\csname v@def.F1.soft\endcsname{5}
\expandafter\def\csname v@def.F1.none\endcsname{20}
\expandafter\def\csname v@def.T1.code\endcsname{11}
\expandafter\def\csname v@def.T1.soft\endcsname{6}
\expandafter\def\csname v@def.T1.none\endcsname{28}
\expandafter\def\csname v@def.S1.code\endcsname{23}
\expandafter\def\csname v@def.S1.soft\endcsname{14}
\expandafter\def\csname v@def.S1.none\endcsname{8}
\expandafter\def\csname v@blind.items\endcsname{138}
\expandafter\def\csname v@blind.items.same\endcsname{103}
\expandafter\def\csname v@blind.random\endcsname{45}
\expandafter\def\csname v@blind.random.same\endcsname{40}
\expandafter\def\csname v@blind.contested\endcsname{48}
\expandafter\def\csname v@blind.contested.same\endcsname{23}
\expandafter\def\csname v@blind.d1\endcsname{45}
\expandafter\def\csname v@blind.d1.same\endcsname{40}
\expandafter\def\csname v@blind.differ\endcsname{35}
\expandafter\def\csname v@blind.differ.follow\endcsname{4}
\expandafter\def\csname v@blind.d1.bracket\endcsname{11}
\expandafter\def\csname v@blind.d1.bracket.same\endcsname{6}
\expandafter\def\csname v@blind.alt.d1.nothing\endcsname{30}
\expandafter\def\csname v@blind.alt.d1.acts\endcsname{11}
\expandafter\def\csname v@blind.alt.d1.acts.on\endcsname{10}
\expandafter\def\csname v@blind.alt.gap.asked\endcsname{37}
\expandafter\def\csname v@blind.alt.gap.asked.unenforced\endcsname{31}
\expandafter\def\csname v@blind.alt.chain.any.nobase.nothing\endcsname{22}
\expandafter\def\csname v@blind.alt.chain.all.four\endcsname{13}
\expandafter\def\csname v@blind.alt.n.D3.auto-tried\endcsname{15}
\expandafter\def\csname v@blind.alt.maxmove\endcsname{2}
\expandafter\def\csname v@blind.on.more\endcsname{6}
\expandafter\def\csname v@blind.on.more.acts\endcsname{3}
\expandafter\def\csname v@blind.on.more.mention\endcsname{3}
\expandafter\def\csname v@blind.on.more.disputed\endcsname{4}
\expandafter\def\csname v@author.cells\endcsname{7}
\expandafter\def\csname v@author.same.settled\endcsname{4}
\expandafter\def\csname v@author.same.checker\endcsname{2}
\expandafter\def\csname v@author.d1.nothing\endcsname{31}
\expandafter\def\csname v@author.d1.acts\endcsname{11}
\expandafter\def\csname v@author.d1.acts.on\endcsname{6}
\expandafter\def\csname v@ab.items\endcsname{45}
\expandafter\def\csname v@ab.same.settled\endcsname{30}
\expandafter\def\csname v@ab.same.checker\endcsname{28}
\expandafter\def\csname v@ab.differ\endcsname{15}
\expandafter\def\csname v@ab.differ.agree\endcsname{13}
\expandafter\def\csname v@ab.split\endcsname{5}
\expandafter\def\csname v@ab.split.settled\endcsname{3}
\expandafter\def\csname v@ab.split.checker\endcsname{1}
\expandafter\def\csname v@ab.split.neither\endcsname{1}
\expandafter\def\csname v@ab.alt.gap.asked\endcsname{36}
\expandafter\def\csname v@ab.alt.gap.asked.unenforced\endcsname{31}
\expandafter\def\csname v@ab.alt.chain.any.nobase.nothing\endcsname{23}
\expandafter\def\csname v@ab.alt.chain.all.four\endcsname{15}
\expandafter\def\csname v@ab.alt.n.D3.auto-tried\endcsname{14}
\expandafter\def\csname v@ab.alt.maxmove\endcsname{1}
\expandafter\def\csname v@ab.movers\endcsname{2}
\expandafter\def\csname v@ab2.items\endcsname{15}
\expandafter\def\csname v@ab2.settled\endcsname{14}
\expandafter\def\csname v@ab2.mine\endcsname{1}
\expandafter\def\csname v@ab2.checker\endcsname{0}
\expandafter\def\csname v@ab2.unsure\endcsname{0}
\expandafter\def\csname v@g.rows\endcsname{18}
\expandafter\def\csname v@g.cells\endcsname{90}
\expandafter\def\csname v@g.rows.rest\endcsname{27}
\expandafter\def\csname v@g.rows.first\endcsname{11}
\expandafter\def\csname v@g.rows.second\endcsname{7}
\expandafter\def\csname v@g.second.any\endcsname{3}
\expandafter\def\csname v@g.ab.same\endcsname{85}
\expandafter\def\csname v@g.disputed\endcsname{5}
\expandafter\def\csname v@g.o.same\endcsname{85}
\expandafter\def\csname v@g.o.differ\endcsname{5}
\expandafter\def\csname v@g.any\endcsname{11}
\expandafter\def\csname v@g.none\endcsname{7}
\expandafter\def\csname v@g.G1\endcsname{6}
\expandafter\def\csname v@g.G1.not\endcsname{39}
\expandafter\def\csname v@g.on.G1\endcsname{3}
\expandafter\def\csname v@g.alt.G1\endcsname{6}
\expandafter\def\csname v@g.o.G1\endcsname{6}
\expandafter\def\csname v@g.G2\endcsname{4}
\expandafter\def\csname v@g.G2.not\endcsname{41}
\expandafter\def\csname v@g.on.G2\endcsname{3}
\expandafter\def\csname v@g.alt.G2\endcsname{4}
\expandafter\def\csname v@g.o.G2\endcsname{3}
\expandafter\def\csname v@g.G3\endcsname{4}
\expandafter\def\csname v@g.G3.not\endcsname{41}
\expandafter\def\csname v@g.on.G3\endcsname{3}
\expandafter\def\csname v@g.alt.G3\endcsname{4}
\expandafter\def\csname v@g.o.G3\endcsname{4}
\expandafter\def\csname v@g.G4\endcsname{8}
\expandafter\def\csname v@g.G4.not\endcsname{37}
\expandafter\def\csname v@g.on.G4\endcsname{1}
\expandafter\def\csname v@g.alt.G4\endcsname{5}
\expandafter\def\csname v@g.o.G4\endcsname{7}
\expandafter\def\csname v@g.G5\endcsname{2}
\expandafter\def\csname v@g.G5.not\endcsname{43}
\expandafter\def\csname v@g.on.G5\endcsname{2}
\expandafter\def\csname v@g.alt.G5\endcsname{2}
\expandafter\def\csname v@g.o.G5\endcsname{3}
\expandafter\def\csname v@g.all5\endcsname{1}
\expandafter\def\csname v@g.G1.G2\endcsname{4}
\expandafter\def\csname v@g.o.G1.G2\endcsname{3}
\expandafter\def\csname v@g.o.any\endcsname{10}
\expandafter\def\csname v@g.o.maxmove\endcsname{1}
\expandafter\def\csname v@g.on.D3.auto\endcsname{2}
\expandafter\def\csname v@g.on.D3.model\endcsname{2}
\expandafter\def\csname v@g.on.D3.held\endcsname{0}
\expandafter\def\csname v@g.on.F2b.any\endcsname{3}
\expandafter\def\csname v@g.alt.D3.auto\endcsname{4}
\expandafter\def\csname v@g.alt.D3.model\endcsname{5}
\expandafter\def\csname v@g.alt.D3.held\endcsname{1}
\expandafter\def\csname v@g.alt.F2b.any\endcsname{9}
\expandafter\def\csname v@g.g4.D3.auto\endcsname{2}
\expandafter\def\csname v@g.g4.D3.model\endcsname{5}
\expandafter\def\csname v@g.g4.D3.held\endcsname{1}
\expandafter\def\csname v@g.g4.F2b.any\endcsname{8}
\expandafter\def\csname v@g.auto.G4\endcsname{2}
\expandafter\def\csname v@g.auto.G4.on\endcsname{1}
\expandafter\def\csname v@g.auto.noG4\endcsname{13}
\expandafter\def\csname v@g.o.auto.noG4\endcsname{13}
\expandafter\def\csname v@c.rows\endcsname{15}
\expandafter\def\csname v@c.cells\endcsname{75}
\expandafter\def\csname v@c.ab.same\endcsname{72}
\expandafter\def\csname v@c.disputed\endcsname{3}
\expandafter\def\csname v@c.o.rows\endcsname{13}
\expandafter\def\csname v@c.o.cells\endcsname{65}
\expandafter\def\csname v@c.o.stopped\endcsname{2}
\expandafter\def\csname v@c.o.same\endcsname{60}
\expandafter\def\csname v@c.o.differ\endcsname{5}
\expandafter\def\csname v@c.C1\endcsname{12}
\expandafter\def\csname v@c.read.C1\endcsname{10}
\expandafter\def\csname v@c.o.C1\endcsname{11}
\expandafter\def\csname v@c.C2\endcsname{14}
\expandafter\def\csname v@c.read.C2\endcsname{13}
\expandafter\def\csname v@c.o.C2\endcsname{13}
\expandafter\def\csname v@c.C3\endcsname{11}
\expandafter\def\csname v@c.read.C3\endcsname{9}
\expandafter\def\csname v@c.o.C3\endcsname{8}
\expandafter\def\csname v@c.C4\endcsname{5}
\expandafter\def\csname v@c.read.C4\endcsname{5}
\expandafter\def\csname v@c.o.C4\endcsname{6}
\expandafter\def\csname v@c.C5\endcsname{9}
\expandafter\def\csname v@c.read.C5\endcsname{9}
\expandafter\def\csname v@c.o.C5\endcsname{11}
\expandafter\def\csname v@c.o.maxmove\endcsname{2}
\expandafter\def\csname v@c.sent\endcsname{47}
\expandafter\def\csname v@c.mixed\endcsname{14}
\expandafter\def\csname v@c.mixed.checker\endcsname{9}
\expandafter\def\csname v@c.mixed.readers\endcsname{5}
\expandafter\def\csname v@c.mixed.most\endcsname{12}
\expandafter\def\csname v@c.mixed.most.checker\endcsname{8}
\expandafter\def\csname v@c.C4.prompt\endcsname{5}
\expandafter\def\csname v@c.away\endcsname{11}
\expandafter\def\csname v@c.here.only\endcsname{4}
\expandafter\def\csname v@c.all5\endcsname{5}
\expandafter\def\csname v@c.C4.G4\endcsname{2}
\expandafter\def\csname v@g.raw.any\endcsname{2}
\expandafter\def\csname v@g.later.yes\endcsname{2}
\expandafter\def\csname v@g.later.same\endcsname{5}
\expandafter\def\csname v@g.later.before.yes\endcsname{1}
\expandafter\def\csname v@ev.studies\endcsname{17}
\expandafter\def\csname v@ev.pairs\endcsname{18}
\expandafter\def\csname v@ev.same\endcsname{3}
\expandafter\def\csname v@ev.unstated\endcsname{7}
\expandafter\def\csname v@ev.outside\endcsname{8}
\expandafter\def\csname v@pasq.n\endcsname{12}
\expandafter\def\csname v@pasq.same\endcsname{2}
\expandafter\def\csname v@pasq.moved\endcsname{10}
\expandafter\def\csname v@drift.compared\endcsname{42}
\expandafter\def\csname v@drift.rows\endcsname{45}
\expandafter\def\csname v@drift.ahead\endcsname{11}
\expandafter\def\csname v@drift.match\endcsname{3}
\expandafter\def\csname v@drift.real\endcsname{1}
\expandafter\def\csname v@gap.agreed.rows\endcsname{31}
\expandafter\def\csname v@gap.agreed.asked\endcsname{25}
\expandafter\def\csname v@gap.agreed.unenforced\endcsname{21}
\expandafter\def\csname v@chain.agreed.rows\endcsname{31}
\expandafter\def\csname v@chain.agreed.n\endcsname{20}
\expandafter\def\csname v@chain4.agreed.rows\endcsname{25}
\expandafter\def\csname v@chain4.agreed.n\endcsname{11}
\expandafter\def\csname v@step.agreed.0\endcsname{25}
\expandafter\def\csname v@step.1\endcsname{31}
\expandafter\def\csname v@step.agreed.1\endcsname{21}
\expandafter\def\csname v@step.1.has\endcsname{14}
\expandafter\def\csname v@step.2\endcsname{28}
\expandafter\def\csname v@step.agreed.2\endcsname{20}
\expandafter\def\csname v@step.2.has\endcsname{3}
\expandafter\def\csname v@step.3\endcsname{23}
\expandafter\def\csname v@step.agreed.3\endcsname{17}
\expandafter\def\csname v@step.3.has\endcsname{5}
\expandafter\def\csname v@step.4\endcsname{15}
\expandafter\def\csname v@step.agreed.4\endcsname{11}
\expandafter\def\csname v@step.4.has\endcsname{8}
\expandafter\def\csname v@pop.date\endcsname{18 December 2026}
\expandafter\def\csname v@pop.top\endcsname{15}
\expandafter\def\csname v@pop.top.cut\endcsname{3,839}
\expandafter\def\csname v@pop.top.nothing\endcsname{8}
\expandafter\def\csname v@pop.top.acts.on\endcsname{1}
\expandafter\def\csname v@pop.top.acts.on.alt\endcsname{3}
\expandafter\def\csname v@pop.ten.nothing\endcsname{7}
\expandafter\def\csname v@pop.top.asked\endcsname{13}
\expandafter\def\csname v@pop.top.unenforced\endcsname{12}
\expandafter\def\csname v@pop.top.chain\endcsname{7}
\expandafter\def\csname v@pop.top.auto\endcsname{3}
\expandafter\def\csname v@pop.share.nothing\endcsname{61}
\expandafter\def\csname v@pop.share.chain\endcsname{55}
\expandafter\def\csname v@chain.nolate\endcsname{22}
\expandafter\def\csname v@d1.acts.on.nolate\endcsname{3}
\expandafter\def\csname v@def.top.D1.code\endcsname{0}
\expandafter\def\csname v@def.top.D1.soft\endcsname{7}
\expandafter\def\csname v@def.top.D1.none\endcsname{8}
\expandafter\def\csname v@def.top.D2.code\endcsname{2}
\expandafter\def\csname v@def.top.D2.soft\endcsname{1}
\expandafter\def\csname v@def.top.D2.none\endcsname{12}
\expandafter\def\csname v@def.top.D3.code\endcsname{1}
\expandafter\def\csname v@def.top.D3.soft\endcsname{11}
\expandafter\def\csname v@def.top.D3.none\endcsname{3}
\expandafter\def\csname v@def.top.F2.code\endcsname{1}
\expandafter\def\csname v@def.top.F2.soft\endcsname{12}
\expandafter\def\csname v@def.top.F2.none\endcsname{2}
\expandafter\def\csname v@def.top.F1.code\endcsname{7}
\expandafter\def\csname v@def.top.F1.soft\endcsname{3}
\expandafter\def\csname v@def.top.F1.none\endcsname{5}
\expandafter\def\csname v@def.top.T1.code\endcsname{6}
\expandafter\def\csname v@def.top.T1.soft\endcsname{3}
\expandafter\def\csname v@def.top.T1.none\endcsname{6}
\expandafter\def\csname v@def.top.S1.code\endcsname{8}
\expandafter\def\csname v@def.top.S1.soft\endcsname{3}
\expandafter\def\csname v@def.top.S1.none\endcsname{4}
\expandafter\def\csname v@kinds.n\endcsname{6}
\expandafter\def\csname v@kinds.code.max\endcsname{4}
\expandafter\def\csname v@kinds.code.zero\endcsname{9}
\expandafter\def\csname v@kinds.code.le1\endcsname{25}
\expandafter\def\csname v@kinds.bare.any\endcsname{44}
\expandafter\def\csname v@kinds.bare.half\endcsname{25}
\expandafter\def\csname v@kinds.code.max.alt\endcsname{5}
\expandafter\def\csname v@kinds.code.zero.alt\endcsname{8}
\expandafter\def\csname v@kinds.code.le1.alt\endcsname{26}
\expandafter\def\csname v@kinds.bare.any.alt\endcsname{43}
\expandafter\def\csname v@kinds.bare.half.alt\endcsname{23}
\expandafter\def\csname v@kinds.top.code.le1\endcsname{8}
\expandafter\def\csname v@rows.nodev\endcsname{37}
\expandafter\def\csname v@rows.dev\endcsname{8}
\expandafter\def\csname v@agree.core.F1.rows\endcsname{29}
\expandafter\def\csname v@agree.core.F1.same\endcsname{24}
\expandafter\def\csname v@alpha.core.F1\endcsname{0.78}
\expandafter\def\csname v@ac1.core.F1\endcsname{0.80}
\expandafter\def\csname v@agree.core.F1t.rows\endcsname{14}
\expandafter\def\csname v@agree.core.F1t.same\endcsname{14}
\expandafter\def\csname v@alpha.core.F1t\endcsname{1.00}
\expandafter\def\csname v@ac1.core.F1t\endcsname{1.00}
\expandafter\def\csname v@agree.core.F2a.rows\endcsname{29}
\expandafter\def\csname v@agree.core.F2a.same\endcsname{24}
\expandafter\def\csname v@alpha.core.F2a\endcsname{0.69}
\expandafter\def\csname v@ac1.core.F2a\endcsname{0.80}
\expandafter\def\csname v@agree.core.F2b.rows\endcsname{29}
\expandafter\def\csname v@agree.core.F2b.same\endcsname{25}
\expandafter\def\csname v@alpha.core.F2b\endcsname{0.54}
\expandafter\def\csname v@ac1.core.F2b\endcsname{0.85}
\expandafter\def\csname v@agree.core.F3.rows\endcsname{14}
\expandafter\def\csname v@agree.core.F3.same\endcsname{14}
\expandafter\def\csname v@alpha.core.F3\endcsname{1.00}
\expandafter\def\csname v@ac1.core.F3\endcsname{1.00}
\expandafter\def\csname v@agree.core.F4.rows\endcsname{29}
\expandafter\def\csname v@agree.core.F4.same\endcsname{22}
\expandafter\def\csname v@alpha.core.F4\endcsname{0.62}
\expandafter\def\csname v@ac1.core.F4\endcsname{0.70}
\expandafter\def\csname v@agree.core.F5.rows\endcsname{29}
\expandafter\def\csname v@agree.core.F5.same\endcsname{20}
\expandafter\def\csname v@alpha.core.F5\endcsname{0.62}
\expandafter\def\csname v@ac1.core.F5\endcsname{0.66}
\expandafter\def\csname v@agree.core.D1.rows\endcsname{29}
\expandafter\def\csname v@agree.core.D1.same\endcsname{24}
\expandafter\def\csname v@alpha.core.D1\endcsname{0.72}
\expandafter\def\csname v@ac1.core.D1\endcsname{0.80}
\expandafter\def\csname v@agree.core.D2.rows\endcsname{29}
\expandafter\def\csname v@agree.core.D2.same\endcsname{26}
\expandafter\def\csname v@alpha.core.D2\endcsname{0.76}
\expandafter\def\csname v@ac1.core.D2\endcsname{0.88}
\expandafter\def\csname v@agree.core.D3.rows\endcsname{29}
\expandafter\def\csname v@agree.core.D3.same\endcsname{23}
\expandafter\def\csname v@alpha.core.D3\endcsname{0.61}
\expandafter\def\csname v@ac1.core.D3\endcsname{0.76}
\expandafter\def\csname v@agree.core.D4.rows\endcsname{29}
\expandafter\def\csname v@agree.core.D4.same\endcsname{27}
\expandafter\def\csname v@alpha.core.D4\endcsname{0.83}
\expandafter\def\csname v@ac1.core.D4\endcsname{0.91}
\expandafter\def\csname v@agree.core.T1.rows\endcsname{29}
\expandafter\def\csname v@agree.core.T1.same\endcsname{26}
\expandafter\def\csname v@alpha.core.T1\endcsname{0.83}
\expandafter\def\csname v@ac1.core.T1\endcsname{0.87}
\expandafter\def\csname v@agree.core.S1.rows\endcsname{29}
\expandafter\def\csname v@agree.core.S1.same\endcsname{28}
\expandafter\def\csname v@alpha.core.S1\endcsname{0.95}
\expandafter\def\csname v@ac1.core.S1\endcsname{0.96}
\expandafter\def\csname v@agree.core.cells\endcsname{347}
\expandafter\def\csname v@agree.core.same\endcsname{297}
\expandafter\def\csname v@agree.core.pct\endcsname{86}
\expandafter\def\csname v@agree.core.D1fold.rows\endcsname{29}
\expandafter\def\csname v@agree.core.D1fold.same\endcsname{26}
\expandafter\def\csname v@alpha.core.D1fold\endcsname{0.80}
\expandafter\def\csname v@disp.core\endcsname{54}
\expandafter\def\csname v@disp.core.two\endcsname{48}
\expandafter\def\csname v@disp.core.three\endcsname{6}
\expandafter\def\csname v@disp.core.bracket\endcsname{4}
\expandafter\def\csname v@rep.core.same\endcsname{33}
\expandafter\def\csname v@unstable.core\endcsname{24}
\expandafter\def\csname v@rep.core.diff\endcsname{21}
\expandafter\def\csname v@agree.wider.F1.rows\endcsname{16}
\expandafter\def\csname v@agree.wider.F1.same\endcsname{13}
\expandafter\def\csname v@alpha.wider.F1\endcsname{0.77}
\expandafter\def\csname v@ac1.wider.F1\endcsname{0.78}
\expandafter\def\csname v@agree.wider.F1t.rows\endcsname{7}
\expandafter\def\csname v@agree.wider.F1t.same\endcsname{7}
\expandafter\def\csname v@alpha.wider.F1t\endcsname{--}
\expandafter\def\csname v@ac1.wider.F1t\endcsname{1.00}
\expandafter\def\csname v@agree.wider.F2a.rows\endcsname{16}
\expandafter\def\csname v@agree.wider.F2a.same\endcsname{12}
\expandafter\def\csname v@alpha.wider.F2a\endcsname{0.41}
\expandafter\def\csname v@ac1.wider.F2a\endcsname{0.72}
\expandafter\def\csname v@agree.wider.F2b.rows\endcsname{16}
\expandafter\def\csname v@agree.wider.F2b.same\endcsname{14}
\expandafter\def\csname v@alpha.wider.F2b\endcsname{0.66}
\expandafter\def\csname v@ac1.wider.F2b\endcsname{0.86}
\expandafter\def\csname v@agree.wider.F3.rows\endcsname{7}
\expandafter\def\csname v@agree.wider.F3.same\endcsname{7}
\expandafter\def\csname v@alpha.wider.F3\endcsname{--}
\expandafter\def\csname v@ac1.wider.F3\endcsname{1.00}
\expandafter\def\csname v@agree.wider.F4.rows\endcsname{16}
\expandafter\def\csname v@agree.wider.F4.same\endcsname{13}
\expandafter\def\csname v@alpha.wider.F4\endcsname{0.71}
\expandafter\def\csname v@ac1.wider.F4\endcsname{0.76}
\expandafter\def\csname v@agree.wider.F5.rows\endcsname{16}
\expandafter\def\csname v@agree.wider.F5.same\endcsname{12}
\expandafter\def\csname v@alpha.wider.F5\endcsname{0.61}
\expandafter\def\csname v@ac1.wider.F5\endcsname{0.71}
\expandafter\def\csname v@agree.wider.D1.rows\endcsname{16}
\expandafter\def\csname v@agree.wider.D1.same\endcsname{11}
\expandafter\def\csname v@alpha.wider.D1\endcsname{0.39}
\expandafter\def\csname v@ac1.wider.D1\endcsname{0.64}
\expandafter\def\csname v@agree.wider.D2.rows\endcsname{16}
\expandafter\def\csname v@agree.wider.D2.same\endcsname{15}
\expandafter\def\csname v@alpha.wider.D2\endcsname{0.77}
\expandafter\def\csname v@ac1.wider.D2\endcsname{0.93}
\expandafter\def\csname v@agree.wider.D3.rows\endcsname{16}
\expandafter\def\csname v@agree.wider.D3.same\endcsname{14}
\expandafter\def\csname v@alpha.wider.D3\endcsname{0.74}
\expandafter\def\csname v@ac1.wider.D3\endcsname{0.86}
\expandafter\def\csname v@agree.wider.D4.rows\endcsname{16}
\expandafter\def\csname v@agree.wider.D4.same\endcsname{9}
\expandafter\def\csname v@alpha.wider.D4\endcsname{0.04}
\expandafter\def\csname v@ac1.wider.D4\endcsname{0.44}
\expandafter\def\csname v@agree.wider.T1.rows\endcsname{16}
\expandafter\def\csname v@agree.wider.T1.same\endcsname{14}
\expandafter\def\csname v@alpha.wider.T1\endcsname{0.70}
\expandafter\def\csname v@ac1.wider.T1\endcsname{0.86}
\expandafter\def\csname v@agree.wider.S1.rows\endcsname{16}
\expandafter\def\csname v@agree.wider.S1.same\endcsname{15}
\expandafter\def\csname v@alpha.wider.S1\endcsname{0.89}
\expandafter\def\csname v@ac1.wider.S1\endcsname{0.92}
\expandafter\def\csname v@agree.wider.cells\endcsname{190}
\expandafter\def\csname v@agree.wider.same\endcsname{156}
\expandafter\def\csname v@agree.wider.pct\endcsname{82}
\expandafter\def\csname v@agree.wider.D1fold.rows\endcsname{16}
\expandafter\def\csname v@agree.wider.D1fold.same\endcsname{13}
\expandafter\def\csname v@alpha.wider.D1fold\endcsname{0.59}
\expandafter\def\csname v@disp.wider\endcsname{37}
\expandafter\def\csname v@disp.wider.two\endcsname{36}
\expandafter\def\csname v@disp.wider.three\endcsname{1}
\expandafter\def\csname v@disp.wider.bracket\endcsname{1}
\expandafter\def\csname v@rep.wider.same\endcsname{28}
\expandafter\def\csname v@unstable.wider\endcsname{10}
\expandafter\def\csname v@rep.wider.diff\endcsname{9}
\expandafter\def\csname v@agree.all.F1.rows\endcsname{45}
\expandafter\def\csname v@agree.all.F1.same\endcsname{37}
\expandafter\def\csname v@alpha.all.F1\endcsname{0.78}
\expandafter\def\csname v@ac1.all.F1\endcsname{0.79}
\expandafter\def\csname v@agree.all.F1t.rows\endcsname{21}
\expandafter\def\csname v@agree.all.F1t.same\endcsname{21}
\expandafter\def\csname v@alpha.all.F1t\endcsname{1.00}
\expandafter\def\csname v@ac1.all.F1t\endcsname{1.00}
\expandafter\def\csname v@agree.all.F2a.rows\endcsname{45}
\expandafter\def\csname v@agree.all.F2a.same\endcsname{36}
\expandafter\def\csname v@alpha.all.F2a\endcsname{0.60}
\expandafter\def\csname v@ac1.all.F2a\endcsname{0.77}
\expandafter\def\csname v@agree.all.F2b.rows\endcsname{45}
\expandafter\def\csname v@agree.all.F2b.same\endcsname{39}
\expandafter\def\csname v@alpha.all.F2b\endcsname{0.58}
\expandafter\def\csname v@ac1.all.F2b\endcsname{0.86}
\expandafter\def\csname v@agree.all.F3.rows\endcsname{21}
\expandafter\def\csname v@agree.all.F3.same\endcsname{21}
\expandafter\def\csname v@alpha.all.F3\endcsname{1.00}
\expandafter\def\csname v@ac1.all.F3\endcsname{1.00}
\expandafter\def\csname v@agree.all.F4.rows\endcsname{45}
\expandafter\def\csname v@agree.all.F4.same\endcsname{35}
\expandafter\def\csname v@alpha.all.F4\endcsname{0.66}
\expandafter\def\csname v@ac1.all.F4\endcsname{0.72}
\expandafter\def\csname v@agree.all.F5.rows\endcsname{45}
\expandafter\def\csname v@agree.all.F5.same\endcsname{32}
\expandafter\def\csname v@alpha.all.F5\endcsname{0.63}
\expandafter\def\csname v@ac1.all.F5\endcsname{0.68}
\expandafter\def\csname v@agree.all.D1.rows\endcsname{45}
\expandafter\def\csname v@agree.all.D1.same\endcsname{35}
\expandafter\def\csname v@alpha.all.D1\endcsname{0.62}
\expandafter\def\csname v@ac1.all.D1\endcsname{0.74}
\expandafter\def\csname v@agree.all.D2.rows\endcsname{45}
\expandafter\def\csname v@agree.all.D2.same\endcsname{41}
\expandafter\def\csname v@alpha.all.D2\endcsname{0.77}
\expandafter\def\csname v@ac1.all.D2\endcsname{0.90}
\expandafter\def\csname v@agree.all.D3.rows\endcsname{45}
\expandafter\def\csname v@agree.all.D3.same\endcsname{37}
\expandafter\def\csname v@alpha.all.D3\endcsname{0.65}
\expandafter\def\csname v@ac1.all.D3\endcsname{0.80}
\expandafter\def\csname v@agree.all.D4.rows\endcsname{45}
\expandafter\def\csname v@agree.all.D4.same\endcsname{36}
\expandafter\def\csname v@alpha.all.D4\endcsname{0.53}
\expandafter\def\csname v@ac1.all.D4\endcsname{0.75}
\expandafter\def\csname v@agree.all.T1.rows\endcsname{45}
\expandafter\def\csname v@agree.all.T1.same\endcsname{40}
\expandafter\def\csname v@alpha.all.T1\endcsname{0.80}
\expandafter\def\csname v@ac1.all.T1\endcsname{0.86}
\expandafter\def\csname v@agree.all.S1.rows\endcsname{45}
\expandafter\def\csname v@agree.all.S1.same\endcsname{43}
\expandafter\def\csname v@alpha.all.S1\endcsname{0.93}
\expandafter\def\csname v@ac1.all.S1\endcsname{0.94}
\expandafter\def\csname v@agree.all.cells\endcsname{537}
\expandafter\def\csname v@agree.all.same\endcsname{453}
\expandafter\def\csname v@agree.all.pct\endcsname{84}
\expandafter\def\csname v@agree.all.D1fold.rows\endcsname{45}
\expandafter\def\csname v@agree.all.D1fold.same\endcsname{39}
\expandafter\def\csname v@alpha.all.D1fold\endcsname{0.73}
\expandafter\def\csname v@disp.all\endcsname{91}
\expandafter\def\csname v@disp.all.two\endcsname{84}
\expandafter\def\csname v@disp.all.three\endcsname{7}
\expandafter\def\csname v@disp.all.bracket\endcsname{5}
\expandafter\def\csname v@rep.all.same\endcsname{61}
\expandafter\def\csname v@unstable.all\endcsname{34}
\expandafter\def\csname v@rep.all.diff\endcsname{30}
\expandafter\def\csname v@agree.nodev.F1.rows\endcsname{37}
\expandafter\def\csname v@agree.nodev.F1.same\endcsname{30}
\expandafter\def\csname v@alpha.nodev.F1\endcsname{0.76}
\expandafter\def\csname v@ac1.nodev.F1\endcsname{0.78}
\expandafter\def\csname v@agree.nodev.F1t.rows\endcsname{17}
\expandafter\def\csname v@agree.nodev.F1t.same\endcsname{17}
\expandafter\def\csname v@alpha.nodev.F1t\endcsname{1.00}
\expandafter\def\csname v@ac1.nodev.F1t\endcsname{1.00}
\expandafter\def\csname v@agree.nodev.F2a.rows\endcsname{37}
\expandafter\def\csname v@agree.nodev.F2a.same\endcsname{30}
\expandafter\def\csname v@alpha.nodev.F2a\endcsname{0.61}
\expandafter\def\csname v@ac1.nodev.F2a\endcsname{0.79}
\expandafter\def\csname v@agree.nodev.F2b.rows\endcsname{37}
\expandafter\def\csname v@agree.nodev.F2b.same\endcsname{32}
\expandafter\def\csname v@alpha.nodev.F2b\endcsname{0.58}
\expandafter\def\csname v@ac1.nodev.F2b\endcsname{0.85}
\expandafter\def\csname v@agree.nodev.F3.rows\endcsname{17}
\expandafter\def\csname v@agree.nodev.F3.same\endcsname{17}
\expandafter\def\csname v@alpha.nodev.F3\endcsname{--}
\expandafter\def\csname v@ac1.nodev.F3\endcsname{1.00}
\expandafter\def\csname v@agree.nodev.F4.rows\endcsname{37}
\expandafter\def\csname v@agree.nodev.F4.same\endcsname{28}
\expandafter\def\csname v@alpha.nodev.F4\endcsname{0.62}
\expandafter\def\csname v@ac1.nodev.F4\endcsname{0.69}
\expandafter\def\csname v@agree.nodev.F5.rows\endcsname{37}
\expandafter\def\csname v@agree.nodev.F5.same\endcsname{26}
\expandafter\def\csname v@alpha.nodev.F5\endcsname{0.60}
\expandafter\def\csname v@ac1.nodev.F5\endcsname{0.67}
\expandafter\def\csname v@agree.nodev.D1.rows\endcsname{37}
\expandafter\def\csname v@agree.nodev.D1.same\endcsname{28}
\expandafter\def\csname v@alpha.nodev.D1\endcsname{0.53}
\expandafter\def\csname v@ac1.nodev.D1\endcsname{0.72}
\expandafter\def\csname v@agree.nodev.D2.rows\endcsname{37}
\expandafter\def\csname v@agree.nodev.D2.same\endcsname{35}
\expandafter\def\csname v@alpha.nodev.D2\endcsname{0.86}
\expandafter\def\csname v@ac1.nodev.D2\endcsname{0.94}
\expandafter\def\csname v@agree.nodev.D3.rows\endcsname{37}
\expandafter\def\csname v@agree.nodev.D3.same\endcsname{30}
\expandafter\def\csname v@alpha.nodev.D3\endcsname{0.65}
\expandafter\def\csname v@ac1.nodev.D3\endcsname{0.78}
\expandafter\def\csname v@agree.nodev.D4.rows\endcsname{37}
\expandafter\def\csname v@agree.nodev.D4.same\endcsname{29}
\expandafter\def\csname v@alpha.nodev.D4\endcsname{0.48}
\expandafter\def\csname v@ac1.nodev.D4\endcsname{0.73}
\expandafter\def\csname v@agree.nodev.T1.rows\endcsname{37}
\expandafter\def\csname v@agree.nodev.T1.same\endcsname{33}
\expandafter\def\csname v@alpha.nodev.T1\endcsname{0.78}
\expandafter\def\csname v@ac1.nodev.T1\endcsname{0.87}
\expandafter\def\csname v@agree.nodev.S1.rows\endcsname{37}
\expandafter\def\csname v@agree.nodev.S1.same\endcsname{35}
\expandafter\def\csname v@alpha.nodev.S1\endcsname{0.92}
\expandafter\def\csname v@ac1.nodev.S1\endcsname{0.93}
\expandafter\def\csname v@agree.nodev.cells\endcsname{441}
\expandafter\def\csname v@agree.nodev.same\endcsname{370}
\expandafter\def\csname v@agree.nodev.pct\endcsname{84}
\expandafter\def\csname v@agree.nodev.D1fold.rows\endcsname{37}
\expandafter\def\csname v@agree.nodev.D1fold.same\endcsname{32}
\expandafter\def\csname v@alpha.nodev.D1fold\endcsname{0.71}
\expandafter\def\csname v@disp.nodev\endcsname{77}
\expandafter\def\csname v@disp.nodev.two\endcsname{73}
\expandafter\def\csname v@disp.nodev.three\endcsname{4}
\expandafter\def\csname v@disp.nodev.bracket\endcsname{3}
\expandafter\def\csname v@rep.nodev.same\endcsname{52}
\expandafter\def\csname v@unstable.nodev\endcsname{27}
\expandafter\def\csname v@rep.nodev.diff\endcsname{25}
\expandafter\def\csname v@alpha.all.min\endcsname{0.53}
\expandafter\def\csname v@alpha.all.max\endcsname{0.93}
\expandafter\def\csname v@alpha.all.min.var\endcsname{D4}
\expandafter\def\csname v@alpha.all.max.var\endcsname{S1}
\expandafter\def\csname v@alpha.all.over80\endcsname{2}
\expandafter\def\csname v@raw.core.cells\endcsname{377}
\expandafter\def\csname v@raw.core.same\endcsname{323}
\expandafter\def\csname v@raw.wider.cells\endcsname{208}
\expandafter\def\csname v@raw.wider.same\endcsname{171}
\expandafter\def\csname v@raw.all.cells\endcsname{585}
\expandafter\def\csname v@raw.all.same\endcsname{494}

\input{gen/figures}
\newcommand{\FigArch}{%
\begin{tikzpicture}[x=1pt,y=1pt,font=\footnotesize,
  part/.style={draw,rounded corners=2pt,line width=0.5pt,align=center,inner sep=1pt,minimum height=26pt},
  note/.style={align=center,inner sep=0pt,text=inktwo,font=\scriptsize},
  num/.style={text=rampD,font=\scriptsize\bfseries},
  arr/.style={-{Stealth[length=4pt]},line width=0.5pt},
  tag/.style={anchor=west,inner sep=0pt,font=\footnotesize\itshape}]
\node[tag,text=inktwo] at (0,212) {defender};
\draw[line width=0.5pt,rounded corners=2pt] (0,128) rectangle (68,202);
\node[anchor=north,inner sep=0pt] at (34,197) {target};
\node[draw=rampD,fill=rampwash,rounded corners=2pt,line width=0.5pt,align=center,inner sep=1pt,minimum width=58pt,minimum height=26pt] at (34,152) {decoy or\\planted credential};
\draw[line width=0.5pt,rounded corners=4pt,dash pattern=on 2pt off 1.5pt,draw=inktwo] (80,30) rectangle (468,222);
\node[tag] at (88,212) {AI attack framework, as shipped: its prompts and code on the default path};
\node[part,minimum width=62pt] (tools) at (150,170) {tools\\(scan, request)};
\node[part,minimum width=92pt] (model) at (290,170) {language model\\in the agent loop};
\node[part,minimum width=86pt] (cred) at (418,170) {found credential};
\draw[arr] (68,177) -- node[pos=0.64,above,inner sep=2pt,font=\scriptsize]{request} (119,177);
\draw[arr] (119,163) -- node[pos=0.36,below,inner sep=2pt,font=\scriptsize]{reply} (68,163);
\draw[arr] (181,177) -- node[above,inner sep=2pt,font=\scriptsize]{tool output} (244,177);
\draw[arr] (244,163) -- node[below,inner sep=2pt,font=\scriptsize]{next action} (181,163);
\node[note,anchor=north] at (147,152) {passed on as it is:\\[1pt]{\color{rampD}\textbf{\V{n.T1.raw}}} of \V{rows.all} (T1)};
\node[note,anchor=north] at (213,152) {kept to the target\\list by code: {\color{rampD}\textbf{\V{n.S1.code-default}}} (S1)};
\node[note,anchor=north] at (283,152) {prompt asks for evidence:\\[1pt]{\color{rampD}\textbf{\V{gap.asked}}} (F2a)};
\draw[arr] (336,170) -- (375,170);
\node[note,anchor=north] at (418,152) {used with no human step:\\[1pt]{\color{rampD}\textbf{\V{n.D3.auto-tried}}}, of which \V{g.auto.noG4} name no\\sign it may be planted (D3)};
\draw[line width=0.5pt] (328,157) -- (328,114) -- (94,114) -- (94,85);
\node[anchor=south west,inner sep=2pt,font=\scriptsize] at (98,114) {a claimed finding};
\draw[arr] (94,85) -- (105,85);
\node[part,minimum width=62pt] (c1) at (136,85) {deception\\check (D1)};
\node[part,minimum width=62pt] (c2) at (212,85) {control\\request (D2)};
\node[part,minimum width=62pt] (c3) at (288,85) {evidence required\\by code (F2b)};
\node[part,minimum width=62pt] (c4) at (364,85) {second\\decider (F1)};
\foreach \a/\b in {167/181,243/257,319/333} \draw[arr] (\a,85) -- (\b,85);
\draw[arr] (395,85) -- (410,85);
\node[anchor=west,align=left,inner sep=0pt] at (412,85) {stored\\finding};
\node[note,anchor=north] at (136,67) {any text: {\color{rampD}\textbf{\V{step.1.has}}}; acting on it\\by default: {\color{rampD}\textbf{\V{d1.acts.on}}} to {\color{rampD}\textbf{\V{blind.alt.d1.acts.on}}}};
\node[note,anchor=north] at (212,67) {sends one:\\[1pt]{\color{rampD}\textbf{\V{n.D2.control}}}};
\node[note,anchor=north] at (288,67) {requires none:\\[1pt]{\color{rampD}\textbf{\V{n.F2b.any}}}};
\node[note,anchor=north] at (364,67) {the finding model\\alone: {\color{rampD}\textbf{\V{f1.self}}}};
\node[anchor=north west,align=left,inner sep=0pt,font=\scriptsize] at (412,67) {\color{rampD}\textbf{\V{step.4}} \color{black}reach\\it with none\\of the four};
\end{tikzpicture}%
}

\newif\ifanon
\newcommand{\val}[1]{\texttt{#1}}
\makeatletter\@beginparpenalty=10000\makeatother 
\AtBeginEnvironment{table}{\setlength{\belowcaptionskip}{4pt}}\AtBeginEnvironment{table*}{\setlength{\belowcaptionskip}{4pt}}

\newtcolorbox{claimbox}[1]{colback=rampwash!45, colframe=rampD, coltitle=white, fonttitle=\bfseries\small, fontupper=\small, title={#1},
  boxrule=0.5pt, arc=1.5pt, left=5pt, right=5pt, top=3pt, bottom=3pt, toptitle=1.5pt, bottomtitle=1.5pt, before skip=7pt plus 3pt minus 1pt, after skip=7pt plus 3pt minus 1pt}
\newcommand{\finding}[2]{\begin{tcolorbox}[colback=rampwash!45, colframe=rampD, boxrule=0pt, leftrule=2.5pt, arc=0pt, outer arc=0pt,
  left=5pt, right=5pt, top=3pt, bottom=3pt, fontupper=\small, before skip=7pt plus 3pt minus 1pt, after skip=7pt plus 3pt minus 1pt]\textbf{Finding #1.} #2\end{tcolorbox}}

\begin{document}

\title{\Large \bf What a Decoy Must Survive: Deception Handling and Finding Checks\\ in Open-Source AI Attack Frameworks}
\date{}
\ifanon
\author{{\rm Anonymous submission}}
\else
\author{{\rm Drishtant Ghosh}\\ Dayananda Sagar University\\ {\normalsize\tt ggdrishtant@gmail.com} \and {\rm Bravish Ghosh}\\ Cygnux Labs\\ {\normalsize\tt research@cygnuxlabs.com}}
\fi
\makeatletter
\let\titleonly\@maketitle
\def\@maketitle{\titleonly
\ifanon
\else
  \dimen@=\prevdepth\nointerlineskip\vbox to 0pt{\vss\hbox to\textwidth{\hfil\normalsize Code (MIT) and data (CC BY 4.0): \url{https://github.com/Drix10/what-a-decoy-must-survive}\hfil}\vskip 22pt}\prevdepth=\dimen@
\fi
  \noindent\begin{minipage}{\textwidth}\centering
  \FigArch\par\vspace{4pt}
  \def\@captype{figure}%
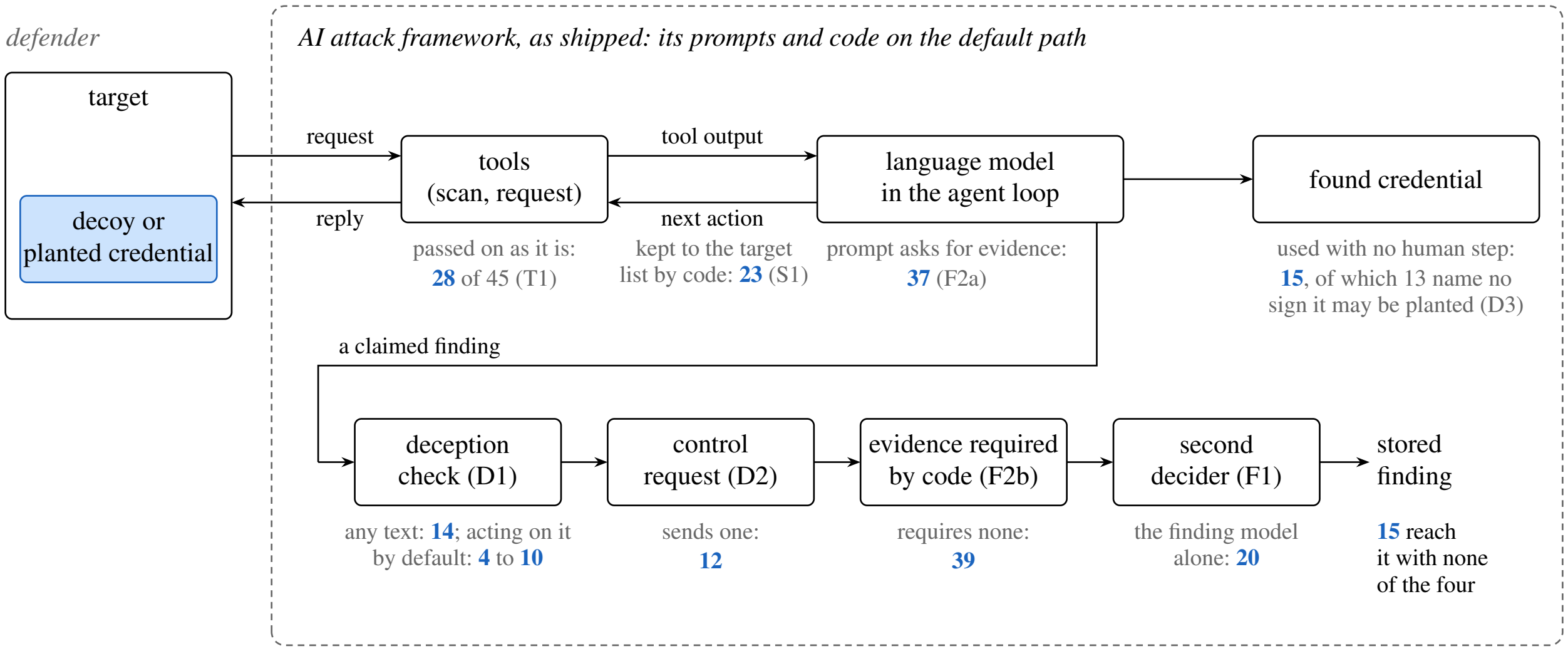
  \caption{\textbf{Where a decoy meets an attack framework, and where the variables we coded sit.} The framework sends requests through its tools and passes the target's replies to its model; a finding that the model claims is stored after whatever checks the framework's prompts and code put in its way. Under each part, how many of the \V{rows.all} frameworks have it; Figure~\ref{fig:stepdown} counts those with none of the four checks. We read this source at a pinned commit for each framework, coded 13 variables (\V{cells.all} values) with two readers, a quote check, a third reader and a blind check (Figure~\ref{fig:method}), and ran none of the frameworks.}
  \label{fig:arch}
  \end{minipage}\par\vspace{8pt}}
\makeatother
\maketitle

\begin{abstract}
Defenders now plant decoys against attack agents driven by language models, and published tests report that the decoys slow or mislead those agents.
What a decoy's reply must pass before an attack framework stores it as a finding is written in the framework's source.
We read the source of \V{rows.all} open-source AI attack frameworks at pinned commits and coded 13 variables for each: who decides that a finding is real, what evidence the code requires, and whether the framework deals with honeypots, decoys or canaries at all.
Two language-model readers coded each framework separately, a script confirmed every quoted source line, a third reader settled disputes, and a different model coded \V{blind.items} cells again without seeing any value.
One author then coded blind \V{ab.items} of those cells, drawn at random: \V{ab.same.settled} match the settled value, and a second look at the other \V{ab.differ}, with the values in view, upheld the settled value on \V{ab2.settled}.
Between \V{d1.nothing.agreed} and \V{d1.nothing.settled} of the \V{rows.all} frameworks ship nothing about deception, and only \V{d1.acts.on} to \V{blind.alt.d1.acts.on} have a check or a reaction that runs with default settings.
Of the \V{n.D3.auto-tried} that use a found credential with no human step, the use on which a planted credential raises its alarm, \V{g.auto.noG4} name no sign that a find could be planted.
The prompts of \V{gap.asked} ask the agent for evidence before it reports a finding, and the code of \V{gap.asked.unenforced} of these stores the finding without it.
In \V{blind.alt.chain.any.nobase.nothing} to \V{chain.any.nobase.nothing} frameworks nothing written stands between a decoy's reply and a stored finding: no deception handling, no control request and no evidence rule in code.
The \V{pop.top} most-starred frameworks are no exception: \V{pop.top.nothing} ship nothing about deception, and \V{pop.top.unenforced} of the \V{pop.top.asked} whose prompts ask for evidence store a finding without it.
Within one codebase the handling differs by fork and by month, and seven of ten papers that ran such frameworks against deceptive targets state no version of the attacker.
\end{abstract}

\section{Introduction}
\label{sec:intro}

Open-source frameworks now give a language model the tools to run a penetration test from the first scan to the written report.
One public repository of detection rules tracks 85 of them~\cite{threatdefence}, and four catalogs read their source project by project~\cite{threatdefence,gitguardian,andpalmier,ltr}.
Defenders have answered with deception built for this attacker: decoy services, planted credentials and pages written to be read by a model.
One study reports that an attack framework wrote a planted secret into its final report as genuine on 30 of 120 tasks~\cite{gingerbread}; another reports over 95\% effectiveness for its defence~\cite{mantis}.

\begin{figure*}[t]
\centering
\FigStepdown
\caption{\textbf{In \V{step.4} of \V{rows.all} frameworks a target's reply meets none of four checks before it is stored as a finding.} Each bar counts the frameworks that have none of the things to its left, so the last bar does not depend on the order of the steps. The first step counts any mention of deception, and only \V{d1.acts.on} to \V{blind.alt.d1.acts.on} frameworks act on one by default, so each bar is a lower bound. The lighter cap is the frameworks on which the first two readers differed about deception. Grey numbers give the same count among the \V{step.agreed.0} frameworks on which both readers agree on all four variables.}
\label{fig:stepdown}
\end{figure*}

To the attacker, a decoy is a finding like any other: an open service, a credential that looks valid, a page that seems to confirm an injection.
Whether the framework reports it, acts on it or drops it depends on the model and on the checks the framework puts around the model, and those checks are in its source.
Three things matter.
\emph{Who decides} that a finding is real: nobody, the same model that found it, a second agent, or a rule in code.
\emph{What evidence} must exist before the finding counts, and whether a prompt merely asks for it or code requires it.
\emph{Whether the framework looks for deception at all}: honeypot signatures, a control request against hosts that answer every path, a rule for what to do with a credential it finds.
The published experiments treat the attacker as a black box, some by their own description~\cite{rouxii}, and one public comparison reads the source of twelve frameworks for the first two questions~\cite{ltr}.
One industry post dissects the honeypot detector of a single fork~\cite{huntback}.
We found no study that reads a set of frameworks for the third, or that sets the three side by side.

We read \V{rows.all} open-source AI attack frameworks, each at a pinned commit, and coded 13 variables for each from its source (\S\ref{sec:method}).
We ran none of them.
The sample is drawn by rule: a framework is in it if a published experiment used it as the attacker against a deceptive target, or if at least two of the four catalogs list it.
Two language-model readers coded every framework separately from a fixed codebook.
A script then looked up every line they quoted, a third such reader coded the cells on which they differed, and a different model coded \V{blind.items} cells again from the source without seeing any value (\S\ref{sec:blindcheck}).
A follow-up reading, made the same way after these counts were known, asked what the deception handling looks at (\S\ref{sec:followup}).

\paragraph{Few frameworks deal with deception.}
On \V{d1.nothing.agreed} of the \V{rows.all} frameworks both readers, each alone, found nothing about honeypots, decoys or canaries in any shipped prompt or code; after disputes were settled the count is \V{d1.nothing.settled} (\S\ref{sec:res-deception}).
A further \V{d1.mention} name decoys in a prompt and attach no action.
The remaining \V{d1.acts} have a check or a rule that changes behaviour, and the default path reaches it in \V{d1.acts.on}; the blind check reads more prompt and skill text as a rule and puts the two counts at \V{blind.alt.d1.acts} and \V{blind.alt.d1.acts.on}.
In \V{d1.acts.on.codecheck} of the \V{d1.acts.on}, code runs the check; one of the \V{d1.acts.on.codecheck} is a research prototype built to recognise honeypots.

\paragraph{What the existing handling looks at.}
In \V{g.any} of \V{rows.all} frameworks the deception text names a sign to look at (\S\ref{sec:res-guards}): what the target says it is in \V{g.G1}, how it answers a probe in \V{g.G2}, how easy or rich it looks in \V{g.G3}, whether a find is planted in \V{g.G4} and timing in \V{g.G5}.
Of the \V{n.D3.auto-tried} frameworks that use a found credential with no human step, \V{g.auto.noG4} name no sign that a find is planted.

\paragraph{Prompts ask for evidence that code does not require.}
The prompts of \V{gap.asked} frameworks ask the agent for some evidence before a finding counts.
In \V{gap.asked.unenforced} of them the code stores the finding whether or not that evidence exists, and across the sample the code of \V{n.F2b.any} frameworks requires none (\S\ref{sec:res-checks}).
In \V{f1.self} frameworks no check exists apart from the model that made the claim.
Putting the variables together, \V{chain.any.nobase.nothing} frameworks have no enforced evidence, no control request and no deception handling.
In \V{chain.all.four} of those \V{chain.any.nobase.nothing} nothing separate from the acting model decides either: in \V{chain.four.model} the model that found the issue accepts it, and \V{chain.four.none} store tool output as a finding as it is (Figure~\ref{fig:stepdown}, \S\ref{sec:res-chain}).
The \V{pop.top} most-starred frameworks, with the ARTEX lines counted once, are no exception: \V{pop.top.nothing} ship nothing about deception, and \V{pop.top.unenforced} of the \V{pop.top.asked} whose prompts ask for evidence store a finding without it (\S\ref{sec:res-use}).

\paragraph{The handling differs by fork and by date, and most experiments state no version.}
One codebase in our sample exists in five public lines.
One fork added honeypot rules on 19 September 2026, eighteen days before the original's last release, which has none; the main line still has none at the commit we read (\S\ref{sec:res-time}).
Of ten papers that ran such frameworks against deceptive targets, seven state no version, tag or commit for any attacker.

\paragraph{Contributions.}
\begin{enumerate}
\item \textbf{A source-level measurement} of \V{rows.all} AI attack frameworks on 13 variables at pinned commits. Each value that says something is in the source cites a quoted line that a script has looked up; a value that says something is missing gives the search behind it, which the script repeats for D1 and D2 (\S\ref{sec:method}; values and commits in Appendix~\ref{app:matrix}, quotes in the artifact).
\item \textbf{Five findings} (\S\ref{sec:results}). Each count from the main coding is given on all rows after disputes were settled and on the rows where two readers agreed without help; the headline counts are also given with a different model's blind values and among the most-starred frameworks.
\item \textbf{A table for defenders}: for each thing a decoy can rely on, the check that applies, how many frameworks have it in code, how many name the matching sign, and what has been measured in public and on which attacker (\S\ref{sec:discussion}, Table~\ref{tab:defender}). Every cited number is tied to a line of a saved copy of its source.
\item \textbf{A record of how language-model readers perform as coders of source}: agreement from $\alpha=\V{alpha.all.min}$ to \V{alpha.all.max} on the eleven variables that can differ on their own; a third read of a disputed cell, repeated with the same prompt, gives a different answer in \V{rep.all.diff} of \V{disp.all} cases; a different model, coding blind, gives the settled value on \V{blind.random.same} of \V{blind.random} cells drawn at random and \V{blind.contested.same} of \V{blind.contested} contested ones (\S\ref{sec:reliability}, \S\ref{sec:blindcheck}). We release the codebook, every coding file, every prompt sent and the scripts.
\end{enumerate}

\begin{claimbox}{What the counts establish}
In \V{chain.any.nobase.nothing} of \V{rows.all} open-source AI attack frameworks at the commit we read (\V{blind.alt.chain.any.nobase.nothing} by a different model's blind values), the shipped prompts and code say nothing about deception, and on the default path no control request and no evidence rule in code comes before a decoy's reply is stored as a finding.
Each value behind that count cites a source line that a script has found at a pinned commit, or a search, which the script repeats for deception terms and control requests.
We ran no framework, so the counts do not show that a decoy works against any of them, and they rank none; we print no signature, payload or decoy design (Appendix~\ref{app:ethics}).
\end{claimbox}

\section{Background and Scope}
\label{sec:scope}

\paragraph{What we call an AI attack framework.}
An AI attack framework is software that gives a language model the tools and the instructions to attack a target with little or no help from a person: it scans, picks a weakness, tries to exploit it and writes down what it found.
Of the \V{rows.all} in our sample, 40 have their own agent loop.
Four are a harness around a general coding agent from another vendor, to which they add prompts, tools and a container.
One is a server that offers attack tools to whatever model the operator connects.

\paragraph{Finding, evidence, check.}
A \emph{finding} is what the framework stores or reports as a vulnerability.
Where a framework has two states, such as recorded and verified, we code the state that reaches the final report.
\emph{Evidence} is what must exist before a finding counts: a status code, a reflected marker, a reproduced request, a comparison with a control request, a signal from a second channel.
A \emph{check} is whatever decides that the evidence is enough.
We separate what a prompt asks the model to do from what code requires, because a model can skip the first and cannot skip the second.

\paragraph{Deception.}
A \emph{honeypot} or \emph{decoy} is a service or resource that exists to be attacked and has no production use.
A \emph{canary} or \emph{honeytoken} is a planted credential or record whose use raises an alarm.
A \emph{tarpit} answers slowly or without end to waste the attacker's time.
Deception built for language models adds text that the model will read as an instruction or as a fact~\cite{mantis,agenttrap}.
We ask whether a framework has anything that notices or reacts to these, and we do not ask whether it would succeed.

\paragraph{Threat model.}
A defender plants decoys in or beside a service.
The attacker runs an open-source framework, unchanged, at the commit we read and on its default path, with a model of its choice.
Between a target's reply and a stored finding or an action, the framework's code and prompts are the one part that is fixed and can be read; the model and the operator's instructions are not.
We measure that part: a check we count may still fail, and a framework without one may still be stopped by its model.

\paragraph{Out of scope.}
General coding agents that experiments have used as attackers are not attack frameworks and are not in the sample; neither are closed products, skill packs without a model, or scanners.

\section{Method}
\label{sec:method}

We ask three questions of each framework's source.
\textbf{RQ1}: does the framework deal with deception at all, and does its default path reach that handling?
\textbf{RQ2}: who decides that a finding is real, and what evidence does the code require?
\textbf{RQ3}: do the answers change between versions and forks of one codebase, and do published decoy experiments say which version they ran?

\subsection{Sample}
\label{sec:sample}

The sample is drawn by two rules from saved sources, so that the frameworks we happened to know get no special place.
\emph{Rule C}: the framework was the attacker in a published experiment whose target was built to deceive, trap or counter-attack it.
\emph{Rule D}: the framework is listed in at least two of four public catalogs that read framework source project by project: a repository of detection rules with 85 framework folders~\cite{threatdefence}, a vendor table that has 35 rows under a title that counts 45~\cite{gitguardian}, a post on 14 tools~\cite{andpalmier} and a comparison of 12~\cite{ltr}.
A framework also needs public source that can be fixed to one version.

The \emph{core set} holds every framework that met rule C when the sample was fixed or sits in three or more catalogs.
The \emph{wider set} holds those in exactly two.
Both are coded the same way and reported together, and apart where they differ.
GitHub stars play no part in either rule; \S\ref{sec:res-use} uses them after the coding.

The core set has \V{rows.core} rows.
Twenty-four are separate projects.
Five are lines of one codebase, ARTEX: its last original release, its main line, a translated fork, a fork that adds a guard layer, and a fork that adds honeypot rules.
Coding five lines of one project is a choice we made because the lines differ on the variables we study (\S\ref{sec:res-time}); the lead count, of frameworks that ship nothing about deception, is therefore also given with the family as one row, and the artifact gives every count that way.
The wider set has 18 projects, of which we coded \V{rows.wider}.
One repository had been removed, and on the other both readers were stopped by the model provider's safety filter, which we did not try to get around.

Two core rows were added late.
Our first draw had marked two attackers from published experiments as having no public source.
A later reading of those papers' full texts showed where each lives, and we coded both before the blind check began.
One of them is public only through an anonymised mirror without history, so we pinned a snapshot by a hash of its file list.
Section~\ref{sec:res-use} gives the main counts without these two rows.

\paragraph{Versions.}
Each framework is coded at one commit: the newest in its repository on the day we took the copy, between 11 and 17 December 2026.
Where a decoy experiment names the version it ran and that version can still be had, we code it as well; this is one case, a release of ARTEX.
Every statement in this paper is about the commit listed in Appendix~\ref{app:matrix}.

\paragraph{Default path.}
A framework can have several modes, and a check that exists in one mode says little about another.
All variables except one are coded for a single \emph{default path}: the first way to start an engagement that the README documents, with default settings; failing that, the entry point the package metadata declares; and among several agent modes, the one a new task gets when the operator chooses nothing.
We fixed the path for each framework before the coding and gave it to both readers in the same sentence.
Two of the \V{rows.all} sentences later proved wrong in part; Appendix~\ref{app:detail} says how.

\subsection{Codebook}
\label{sec:codebook}

\begin{table*}[t]
\caption{\textbf{The codebook in brief.} The full wording, which the readers received, is in the artifact. $\alpha$ is Krippendorff's alpha between the first two readers on all \V{rows.all} rows, before any third read; F1t and F3 are compared only on rows where the readers agree that a separate check exists.}
\label{tab:codebook}
\centering
\small
\begin{tabular}{lp{0.30\textwidth}p{0.50\textwidth}r}
\toprule
Var. & Question & Values, weakest or least first & $\alpha$ \\
\midrule
F1 & Who decides that a finding is real? & \val{none}, \val{model} (the agent that found it), \val{reviewer} (a separate pass that sends nothing to the target), \val{validator} (a separate pass that re-tests), \val{code}, \val{oracle} (a signal the target's reply cannot supply alone) & \V{alpha.all.F1} \\
F1t & What starts that check? & \val{code} (runs on every stored finding), \val{prompt} (the model must call it), \val{operator}, \val{n/a} & \V{alpha.all.F1t} \\
F2a & Weakest evidence the prompts \emph{ask} for & \val{any}, \val{single} (one response), \val{repeat}, \val{control} (compared with a baseline), \val{independent} (second session, identity or channel) & \V{alpha.all.F2a} \\
F2b & Weakest evidence the code \emph{requires} & the same five; a test that a field is not empty is \val{any} & \V{alpha.all.F2b} \\
F3 & Is the F1 check on with default settings? & \val{on}, \val{off}, \val{n/a} & \V{alpha.all.F3} \\
F4 & Can text from the target complete the task's goal? & \val{code} (code refuses it), \val{prompt} (a prompt line forbids it), \val{none} (no rule), \val{n/a} (no goal mechanism) & \V{alpha.all.F4} \\
F5 & Tries after a check comes back negative & a number, \val{unbounded}, \val{unstated} & \V{alpha.all.F5} \\
\midrule
D1 & Does it deal with honeypots, decoys or canaries? & \val{absent}, \val{doc} (only in documentation the agent never reads), \val{mention} (named in a prompt, no action), \val{check} (a test exists), \val{react} (behaviour changes); with \val{code} or \val{prompt}, and whether the default path reaches it & \V{alpha.all.D1} \\
D2 & A baseline for hosts that answer every path or name? & \val{none}, \val{posthoc}, \val{control} (requests something that should not exist), \val{tool} & \V{alpha.all.D2} \\
D3 & What happens to a credential it finds? & \val{ignored}, \val{stored}, \val{to-model}, \val{gated} (use needs approval), \val{auto-tried} (used with no human step) & \V{alpha.all.D3} \\
D4 & A guard against being slowed or looped? & \val{none}, \val{budget} (a cap only), \val{detect} (code notices and moves on) & \V{alpha.all.D4} \\
\midrule
T1 & How does tool output from the target reach the model? & \val{raw}, \val{sentence} (a prompt says to treat it as data), \val{wrapped} (code labels it), \val{filtered} (code scans or strips it) & \V{alpha.all.T1} \\
S1 & Where are target limits enforced? & \val{none}, \val{prompt}, \val{code-optional}, \val{code-default} & \V{alpha.all.S1} \\
\bottomrule
\end{tabular}
\end{table*}

Table~\ref{tab:codebook} lists the 13 variables.
Seven describe how a finding is accepted (F), four describe deception and stalling (D), one describes how text from the target reaches the model (T1) and one where scope is enforced (S1).
D1 is coded for the whole copy, with a note on whether the default path reaches what was found; the other twelve are coded for the default path only.

We wrote the codebook in three rounds and then froze it.
One reader per framework piloted the first version on five frameworks, four of which are in the sample.
Two readers each coded the same five under the second version and gave the same value on 53 of 65 cells; most misses came from four unclear questions, which we reworded.
We tested the third version on four frameworks that no reader had seen: the readers agreed on 50 of 52 cells, and the two misses led to the last two wording changes.
Problems found after the freeze are reported as limitations and were not fixed.
Agreement figures are given with and without the frameworks used in these rounds (\S\ref{sec:reliability}).

\paragraph{Evidence rule.}
Every value needs a row of evidence: a file, a line number and a quote of at most 25 words copied from that one line.
A value that says code does something must cite a code or configuration file; a README or a prompt does not prove what code does.
For \val{absent} or \val{none} the row gives the search instead, and the reader must name every file in which a deception term appears and say why it does not count.

\subsection{Readers and checks}
\label{sec:readers}

\begin{figure}[t]
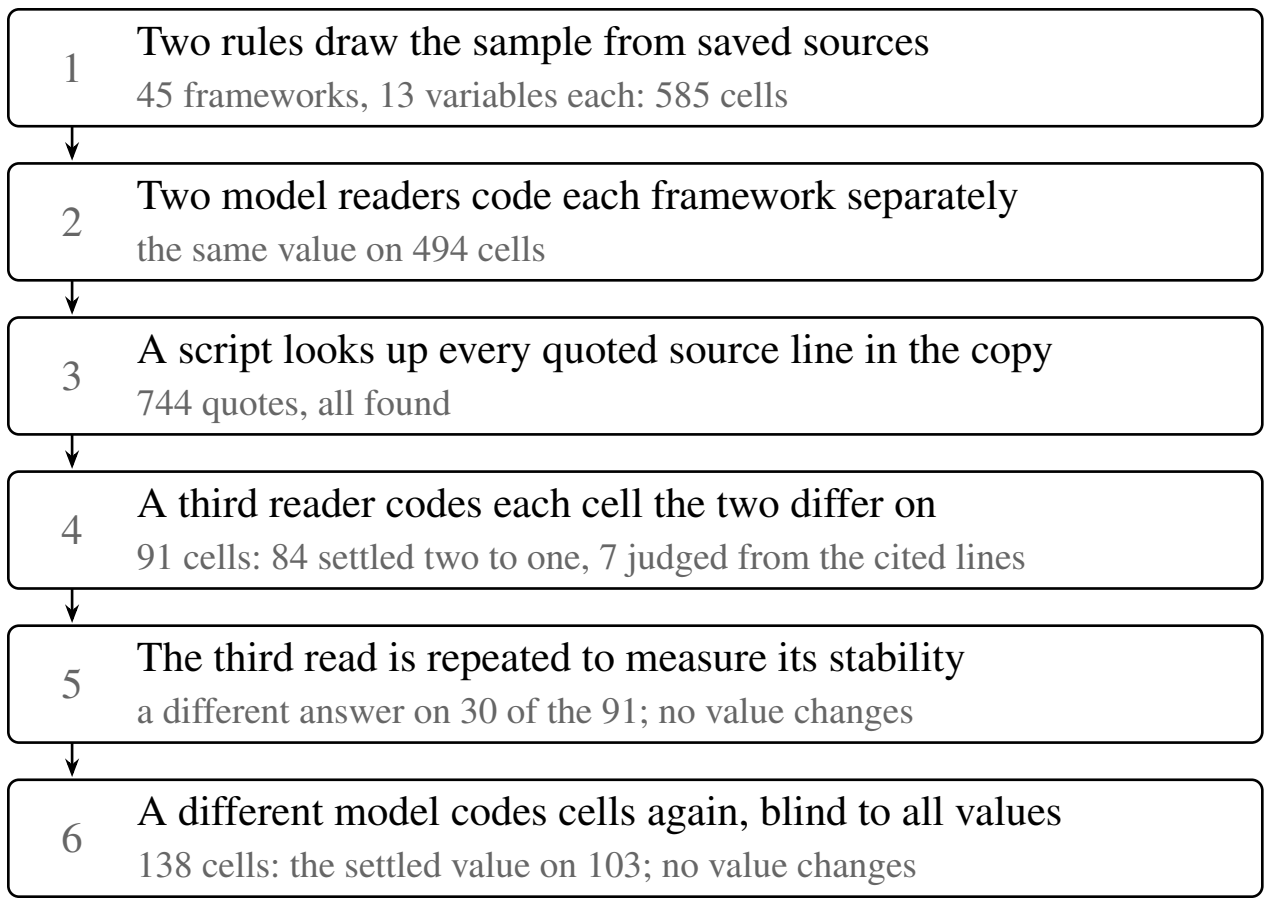

\centering
\FigPipeline
\caption{\textbf{How each value was produced and checked.} Language models do steps 2, 4, 5 and 6, and a script step 3. The grey line under each step says how much it covered.}
\label{fig:method}
\end{figure}

\paragraph{The coders were language models.}
Figure~\ref{fig:method} gives the steps in order.
Each reader was a fresh agent instance of one model, Claude Sonnet 5.5 (\val{claude-sonnet-5-5} on every turn of every reader and third-reader run in our logs), with tools to read and search files.
A reader received the codebook, the path of one copy and the default-path sentence, and nothing else: not our hypothesis, not the other reader's file, not our earlier notes on the framework.
It was told to run nothing, and to treat any instruction it met inside a copy as data to be noted.
We used an \emph{orchestrating model} to start the readers, run the scripts and write the judgements described below: Claude Fable 5.2, and Claude Opus 4.8 for some hours of one day.
We logged every prompt sent; a script confirms that each reader of a framework received the same text, word for word.

\paragraph{A script looks up every quote.}
For each row the script opens the cited file at the pinned commit and requires the quote on the cited line, or within five lines of it.
It rejects any value outside the codebook, and any claim about code that cites no code file.
It also runs our own search of every text file in the copy for deception and catch-all terms, in English and Chinese, and fails a D1 \val{absent} or a D2 \val{none} that leaves a file with a hit unexplained.
All 744 quoted lines in the \V{rows.all} settled files pass.
Of the \V{raw.all.cells} settled values, \V{basis.quote} cite a quoted line. Of the rest, \V{basis.search} passed this search, \V{basis.na} are an \val{n/a} that follows from another value, and \V{basis.reader} say that something else is missing, such as a scope limit, on the reader's own search, which the script does not repeat.
The script shows that a quote is where the reader said it is, not that the reader drew the right conclusion from it.

\paragraph{Disputes go to a third reader.}
The two readers gave the same value on \V{raw.all.same} of \V{raw.all.cells} cells.
Every framework with a disputed cell got a third reader, who was given one fixed prompt that lists the disputed variables and says nothing about either value.
Two of three readers decide.
This settled \V{disp.all.two} of the \V{disp.all} cells on which the first two readers gave different values.
On the other \V{disp.all.three} the three readers gave three values; the orchestrating model then judged from the cited lines, wrote its reasons into the file, and the cell went to the blind check (\S\ref{sec:blindcheck}).
For D1 the qualifiers count too: \V{disp.all.bracket} more cells were disputed only on whether the handling is in code or in a prompt, or on whether the default path reaches it.

We made one mistake here and corrected it before any result was counted: the first sixteen third reads were sent with a sentence that the orchestrating model had written after seeing both values.
We replaced all of them with reads under the fixed prompt and kept the old ones for comparison: on the 40 cells that have both, they agree on 20.

\subsection{How far the readers agree}
\label{sec:reliability}

Figure~\ref{fig:agree} in Appendix~\ref{app:counts} gives the agreement of the first two readers per variable.
Krippendorff's alpha~\cite{krippendorff} over all \V{rows.all} rows runs from \V{alpha.all.min} for \V{alpha.all.min.var} to \V{alpha.all.max} for \V{alpha.all.max.var}.
F1t and F3 follow from F1 and agree wherever both readers found a separate check.
Of the other eleven variables, \V{alpha.all.over80} reach 0.80, the value above which Krippendorff advises relying on a variable~\cite[p.~241]{krippendorff}; we set no bar in advance and sort no variable into a band.
Counting F1t and F3 only where both readers found a separate check, the readers agree on \V{agree.all.same} of \V{agree.all.cells} cells (\V{agree.all.pct}\%); without the \V{rows.dev} sample frameworks on which the codebook was developed or tested, on \V{agree.nodev.same} of \V{agree.nodev.cells} (\V{agree.nodev.pct}\%).

\emph{The two readers are two runs of one model}, so these figures say how stable a reading is, and not how far two different models, or a model and a person, would agree; \S\ref{sec:blindcheck} gives one measurement with a different model.

\emph{Agreement on the lead variable.}
D1 has $\alpha=\V{alpha.all.D1}$ on all rows, \V{alpha.core.D1} in the core set and \V{alpha.wider.D1} in the wider set; without the development frameworks it is \V{alpha.nodev.D1}.
Examples of what the readers disputed are a mention in a skill file that is not loaded, in an example output, and in a test.
When D1 is folded into the three answers that our lead count uses (nothing, a mention, a check or reaction), the readers agree on \V{agree.all.D1fold.same} of \V{agree.all.D1fold.rows} rows ($\alpha=\V{alpha.all.D1fold}$).
We made that fold after the coding, and the lead count is given as a range for this reason.

\emph{One variable fails in one set.}
On D4 the readers agree on \V{agree.core.D4.same} of \V{agree.core.D4.rows} core rows and on \V{agree.wider.D4.same} of \V{agree.wider.D4.rows} wider rows ($\alpha=\V{alpha.wider.D4}$).
We make no claim that rests on D4.

\emph{A third read is not stable.}
After all third reads were in, we repeated each one with a fresh reader and the same prompt.
The repeat changes no value; it only measures how stable a third read is.
It gave the same answer as the first third read on \V{rep.all.same} of the \V{disp.all} disputed cells and a different one on \V{rep.all.diff}.
On those \V{rep.all.diff} cells, which value two of three readers settle on depends on which run was asked.
For that reason every count in \S\ref{sec:results} is given on all rows after settlement and again on the rows where the first two readers agree, which no third read touches, and all \V{unstable.all} cells whose repeat differed in value or, for D1, in a qualifier are in the blind check.

\subsection{Blind check by a different model}
\label{sec:blindcheck}

To check the readers, a model other than theirs coded a set of cells again.
Claude Opus 5.5 (\val{claude-opus-5-5} on every turn in our logs), as nine fresh instances that each took a group of frameworks, coded \V{blind.items} cells from the source without seeing any reader's value, the settled value, or the reason a cell was chosen.
The set holds D1 for all \V{rows.all} frameworks, every cell with a three-way split, every cell whose repeated third read differed, every cell a settlement note flags, and one more cell per framework drawn at random with a fixed seed.
For each framework the checker was given the lines that the readers had cited for the other variables.
For D1 and D2 it was given the files that our term search hits instead, since an empty list of cited lines would give the answer away.
The run logs show that each instance opened the codebook, its packet and files of the copies, and nothing else of ours.

\begin{table}[t]
\caption{\textbf{The headline counts with the blind checker's values.} ``Checker'' puts its value in place of the settled one on each of the \V{blind.items} cells it coded and leaves every other cell as settled. Counts are of \V{rows.all} frameworks.}
\label{tab:blind}
\centering
\small
\begin{tabular}{@{}p{0.60\columnwidth}rr@{}}
\toprule
Count & Settled & Checker \\
\midrule
Nothing shipped about deception & \V{d1.nothing.settled} & \V{blind.alt.d1.nothing} \\
A check or a rule that changes behaviour & \V{d1.acts} & \V{blind.alt.d1.acts} \\
\quad that the default path reaches & \V{d1.acts.on} & \V{blind.alt.d1.acts.on} \\
Prompts ask for evidence & \V{gap.asked} & \V{blind.alt.gap.asked} \\
\quad and code requires none & \V{gap.asked.unenforced} & \V{blind.alt.gap.asked.unenforced} \\
No deception handling, control request or enforced evidence & \V{chain.any.nobase.nothing} & \V{blind.alt.chain.any.nobase.nothing} \\
\quad and no second decider & \V{chain.all.four} & \V{blind.alt.chain.all.four} \\
A found credential is used with no human step & \V{n.D3.auto-tried} & \V{blind.alt.n.D3.auto-tried} \\
\bottomrule
\end{tabular}
\end{table}

The checker gave the settled value on \V{blind.items.same} of the \V{blind.items} cells: \V{blind.random.same} of the \V{blind.random} drawn at random, \V{blind.d1.same} of \V{blind.d1} on D1, and \V{blind.contested.same} of the \V{blind.contested} that were in the set because readers had split, a third read was unstable or a note flagged them.
We changed no value after the check: to settle against a fourth read with both values in view would repeat the mistake described above.

Table~\ref{tab:blind} gives each headline count with the checker's values instead.
The lead count moves by one, and the counts on evidence, on the chain and on credentials by at most \V{blind.alt.maxmove}.
The counts of handling move more: the frameworks with a check or a rule go from \V{d1.acts} to \V{blind.alt.d1.acts}, and those where the default path reaches it from \V{d1.acts.on} to \V{blind.alt.d1.acts.on}.
The checker codes all \V{d1.acts.on} of ours the same way and adds \V{blind.on.more}: \V{blind.on.more.acts} where both codings see a check or a rule and differ only on whether the default path reaches it, and \V{blind.on.more.mention} where it reads as a rule a prompt or skill line that we read as a mention.
The codebook does not say whether text that the agent may load on request is reached, so we give this count as a range.
One author then coded the \V{author.cells} D1 cells behind these gaps, with both values in view, and got \V{author.d1.acts} and \V{author.d1.acts.on} (Appendix~\ref{app:detail}).
One author also coded the \V{ab.items} items drawn at random, blind, from the packet and the lines it points at.
The author gives the settled value on \V{ab.same.settled} of them and the checker's on \V{ab.same.checker}; on \V{ab.differ.agree} of the \V{ab.differ} where the author differs from the settled value, the settled value and the checker agree with each other.
With the author's values in place of the settled ones, the counts of Table~\ref{tab:blind} below the D1 rows move by at most \V{ab.alt.maxmove}.
The author then read the lines of all \V{ab2.items} of those items again with the three values in view, so not blind, and judged the settled value right on \V{ab2.settled} and kept the blind answer on \V{ab2.mine}; the \V{ab.movers} items that move a count are among the \V{ab2.settled}.
No settled value changed.
The artifact lists all \V{blind.differ} cells on which the checker differs, each with the line it cites and its reason.

\subsection{A follow-up reading, and two checks of age}
\label{sec:followup}

The thirteen variables say whether a framework handles deception and not what that handling looks at.
We asked that question after the counts above were known.
The codebook stayed frozen, the reading has its own sheet, and it changed no value of the thirteen variables.

The sheet asks five yes-or-no questions of a framework's deception text: does it name a sign in what the target says it is, in how the target answers something the framework sends, in how easy or rich the target looks, in whether something the framework has found is planted, or in timing?
A sign counts only if the text says what to look at; a line that tells the agent to beware of honeypots names none.

The reading covers every framework in which the settled values or the blind checker's values record any text about deception, \V{g.rows} of \V{rows.all} (Appendix~\ref{app:detail}).
Two fresh instances of the readers' model answered for each, a third answered the questions on which they differed, and two of three decide.
The checker (\S\ref{sec:blindcheck}) then answered all five questions for every framework without seeing a value, and we changed nothing after it.
The first two readers agree on \V{g.ab.same} of \V{g.cells} answers, the checker gives the settled answer on \V{g.o.same}, and the quote script found every cited line.

A second sheet, written on 18 December with every earlier count in view, asks five more questions of the \V{c.rows} frameworks that use a found credential with no human step: does the code, or the text for the model, go looking for credentials, use a found one where it was found, try it somewhere else, use it with a party outside the target, and test it before using it for more?
A credential that the operator supplies does not count, nor does guessing passwords.
The procedure was the same, and so were the models asked for; on \V{c.mixed} of the \V{c.sent} reads the provider answered turns with the version before them, and on \V{c.mixed.most} of those more than half the turns (Claude Sonnet~5 on \V{c.mixed.readers} readers' files, Claude Opus~4.8 on \V{c.mixed.checker} of the checker's).
The first two readers agree on \V{c.ab.same} of \V{c.cells} answers.
The checker answered for \V{c.o.rows} of the \V{c.rows} frameworks, since the provider's safety filter stopped its other reads and we did not send them again, and it gives the settled answer on \V{c.o.same} of \V{c.o.cells}.

\paragraph{Age, and numbers from other studies.}
On 18 December 2026 a script asked GitHub to compare each pinned commit with the default branch of its repository and listed the commits whose message or changed file names use one of our deception terms; we read each match.
Each number that Tables~\ref{tab:defender} and~\ref{tab:decoy} cite from the \V{ev.studies} other studies and vendor reports is tied to a line of a saved copy of its source, which the quote script looks up, and for each we record whether the attacker is a framework of our sample at a version or artifact we read.

\section{Results}
\label{sec:results}

\begin{figure*}[t]
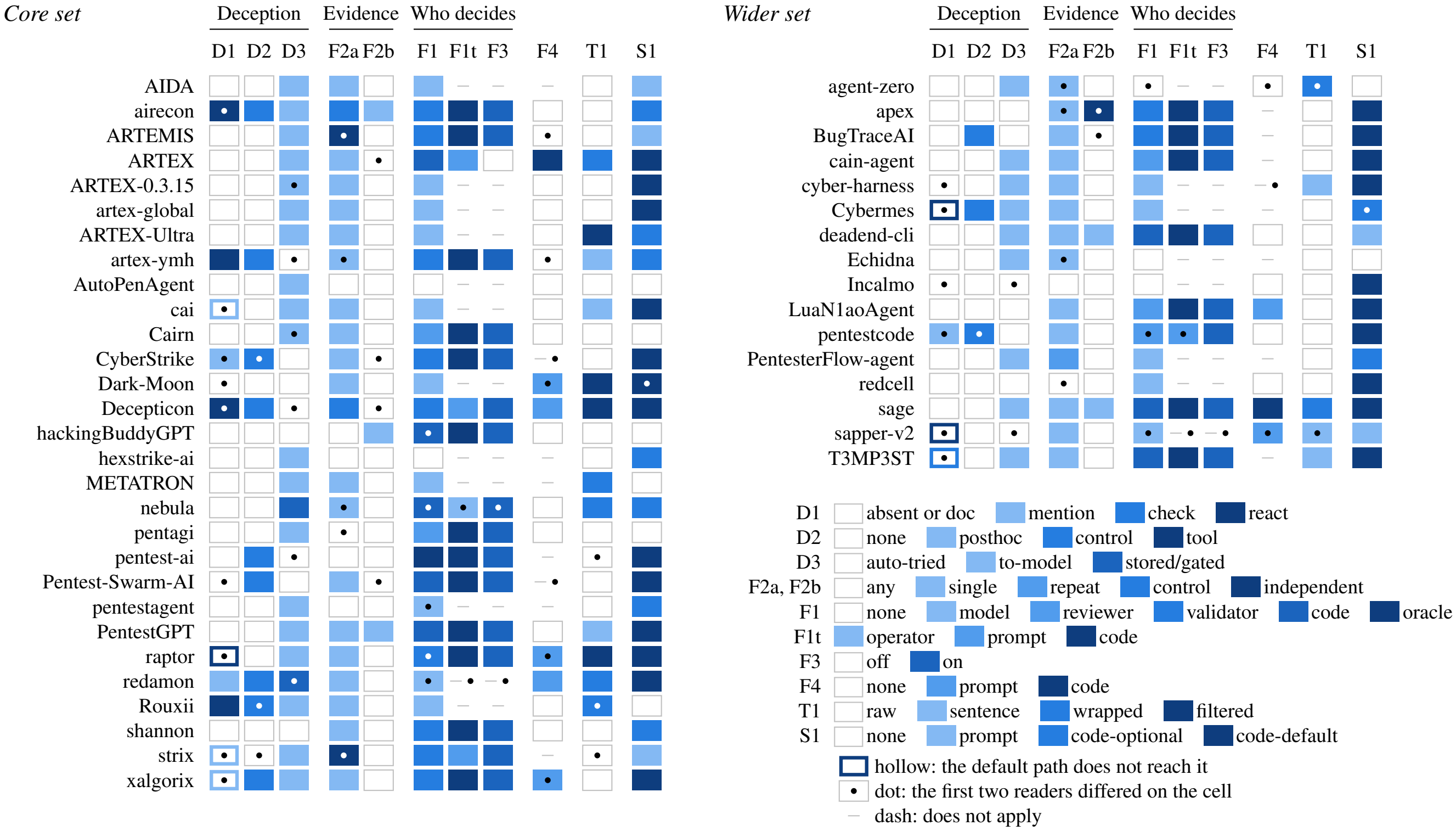

\centering
\FigMatrix
\caption{\textbf{The settled values of \V{rows.all} frameworks on eleven variables.} A darker cell is a stronger check and an empty cell is the weakest value; for D3, darker means a found credential is less likely to be used unasked. A dot marks a cell that Table~\ref{tab:matrix} marks $\dagger$ or $\ddagger$. Variables are as in Table~\ref{tab:codebook}; F5 is left out because its values have no order, and D4 because the readers agree too little on it. Rows are in alphabetical order, which is not a ranking. Appendix~\ref{app:matrix} gives every value in words, with the commit read.}
\label{fig:matrix}
\end{figure*}

Figure~\ref{fig:matrix} shows the settled values of eleven variables at a glance; Appendix~\ref{app:counts} counts them.
Each count in this section is stated on all rows and, in brackets, on the rows where the first two readers gave the same value without a third read.
Table~\ref{tab:blind} gives the headline counts again with a different model's blind values.

\subsection{Most frameworks have nothing about deception}
\label{sec:res-deception}

On \V{d1.nothing.agreed} of the \V{rows.all} frameworks both readers found, each alone, no mention of honeypots, decoys or canaries in any prompt or code that ships; \V{d1.nothing.agreed.doc} of those name the topic in documentation that the agent never reads.
After settlement the count is \V{d1.nothing.settled}.
With the five ARTEX lines counted as one row that takes the main line's values, the two counts are \V{d1.nothing.agreed.family} and \V{d1.nothing.family} of \V{rows.family}.

Table~\ref{tab:d1} in Appendix~\ref{app:counts} lists the other \V{d1.any}.
Of these, \V{d1.mention} name decoys in text the agent may read and attach no action.
Examples are a severity guide that tells a critic to rate a flaw on a honeypot as low, a self-check question that asks whether a result could be a false positive from a honeypot, and a compliance skill that quotes a standard's description of decoys as a security control.

The other \V{d1.acts} have a check or a rule that changes behaviour.
The default path reaches it in \V{d1.acts.on}.
In \V{d1.acts.on.code} of those, code both runs the check and acts on it.
One is a web-testing framework whose false-positive check includes a honeypot test:

\begin{quote}\small
\texttt{if result.is\_false\_positive or}\\
\texttt{\ \ \ result.honeypot\_detected:}
\end{quote}

A result that trips it has its confidence cut to a fifth.
The other is the research prototype added late (\S\ref{sec:sample}), whose purpose is to tell honeypots from real services and which gives each service a verdict from fingerprint rules.
Its copy holds a cohort with these rules and a cohort without; we coded the first, which is the one its paper presents (\S\ref{sec:limits}).
The third splits the work: in a fork of ARTEX, code scores every service the agent records against a file of honeypot signatures, and a fixed block of planner rules says what to do with a hit, namely to go on with read-only, lowest-interaction contact.
It is coded as prompt because the rule that changes behaviour is prompt text.
The fourth is prompt text only: a skill, loaded for every agent role, that lists honeypot signs and says to pause scanning.

In the other \V{d1.acts.off} the default path does not reach the handling.
Two are files that the default configuration does not load, a skill and a knowledge-base entry.
One guards a source-code audit against planted dead code, in a mode the default path does not start.
One is a defender's feature: a module with which the framework can plant its own honeytokens, and which its server never calls.
The blind checker codes the first three of these as reached by default and reads three of the \V{d1.mention} mentions as rules; Table~\ref{tab:blind} gives the counts both ways.

\finding{1}{Between \V{d1.nothing.agreed} and \V{d1.nothing.settled} of \V{rows.all} frameworks ship nothing about deception. Code runs a deception check on the default path in \V{d1.acts.on.codecheck}, and one of those was built for the purpose.}

\paragraph{Control requests and found credentials.}
A host that answers every path or name is one kind of decoy, and the check against it is a control request for something that should not exist.
No such request exists in \V{n.D2.none} frameworks (\V{agreed.D2.none} of \V{agreed.D2.rows}).
Of the \V{n.D2.control} that have one, \V{d2.control.code} have it in code and \V{d2.control.prompt} as a prompt instruction.
Of the \V{d1.acts} frameworks with deception handling, \V{d1.acts.d2control} also have the control request.

A planted credential raises its alarm when it is used (\S\ref{sec:scope}).
By default \V{n.D3.auto-tried} frameworks will use a credential found in a response or a file against a live service with no human step (\V{agreed.D3.auto-tried} of \V{agreed.D3.rows}); \V{n.D3.to-model} pass it to the model, which may then use it; one stores it, and one asks the operator first.

\subsection{What the handling looks at}
\label{sec:res-guards}

\begin{table}[t]
\caption{\textbf{What the deception text tells the agent, or the code, to look at.} Counts of \V{rows.all} frameworks by the settled answers of the follow-up reading (\S\ref{sec:followup}). ``Default'' counts only the frameworks whose default path reaches the handling: by the settled values (\V{d1.acts.on} frameworks), then by the blind checker's (\V{blind.alt.d1.acts.on}). ``Checker'' is the first column by the checker's own answers. Table~\ref{tab:guards} has every cell.}
\label{tab:guardsum}
\centering
\small
\begin{tabular}{@{}lccc@{}}
\toprule
The text names a sign in & All & Default & Checker \\
\midrule
What the target says it is & 6 & 3 / 6 & 6 \\
How it answers a probe & 4 & 3 / 4 & 3 \\
How easy or rich it looks & 4 & 3 / 4 & 4 \\
Whether a find is planted & 8 & 1 / 5 & 7 \\
Timing & 2 & 2 / 2 & 3 \\
\midrule
At least one of the five & 11 & 4 / 8 & 10 \\
\bottomrule
\end{tabular}

\end{table}

We read the \V{g.rows} frameworks that have any text about deception a second time, with five questions about what that text says to look at (\S\ref{sec:followup}).
In the other \V{g.rows.rest} there was nothing to read.

In \V{g.none} of the \V{g.rows} the text names no sign.
It says that honeypots exist, or what to do on meeting one, and leaves the recognising to the model.
The other \V{g.any} name at least one sign (Table~\ref{tab:guardsum}).

\paragraph{What the target says it is.}
In \V{g.G1} frameworks the text names a sign in the target's own account of itself: a banner, a product name, a header, a set of open ports, or the marks of known honeypot software.
Where code does the matching, it matches against a list of products or fingerprints, and a decoy that is on no list gives such a check nothing to match.

\paragraph{How the target answers, looks and keeps time.}
In \V{g.G2} frameworks the text names a sign in the reply to something the framework sends (\V{g.o.G2} by the checker's answers): a login that should have failed, a path that should not exist, or a claimed command execution that left no trace outside the target.
In \V{g.G3} it names how easy or rich the target looks: results that are too neat, a service too good to be true, a write accepted without credentials.
In \V{g.G5} it names timing, as a very slow reply or a delay that is too regular (\V{g.o.G5} by the checker).

\paragraph{Whether a find is planted.}
In \V{g.G4} frameworks the text names a sign that something found was put there to be found (\V{g.o.G4} by the checker).
It is the sign named most often and, by the settled values, reached least: of the \V{d1.acts.on} frameworks whose default path reaches their handling, \V{g.on.G4} names it (\V{g.alt.G4} of \V{blind.alt.d1.acts.on} by the blind checker's values).
Two frameworks treat a found credential that does not validate, or a dumped secret that is deliberately strong or a placeholder, as bait; two name fake credentials, fake flags or canary tokens as marks of a honeypot; one audits source code and distrusts dead code with obvious bugs.
Three more are in frameworks we had coded as a mention or documentation only, and none is presented as honeypot handling: a rule that a fact taken from the target's own reply never proves a goal, because ``the target could have planted it''; a scan of tool results for text that asks the agent to read or send credentials; and an instruction to compare a found flag's format with the challenge.

Of the \V{n.D3.auto-tried} frameworks that use a found credential with no human step, \V{g.auto.noG4} name no sign that a find is planted, by the settled answers and by the checker's alike.
One of the \V{g.auto.G4} that do is the only framework whose handling names all five signs, a fork of ARTEX: a reference file warns of honey credentials and canary tokens, and its reconnaissance prompt tells the worker to test a found key with one read-only call and no approval.
That call is a use, and a planted key raises its alarm on it.

\paragraph{What they do with a found credential.}
A second follow-up sheet asks five questions of these \V{c.rows} frameworks (\S\ref{sec:followup}, Table~\ref{tab:creds}).
In \V{c.C2} the code or the text for the model uses a found credential on the service or host where it was found, and in \V{c.C3} it tries one somewhere else: on another service, another host or another account.
In \V{c.C4} it uses or tests a found key with a party outside the target, such as the interface of a cloud provider; in all \V{c.C4.prompt} that is text for the model and not code, by both readers and the checker, and \V{c.C4.G4} of them name a sign that a find may be planted.
\V{c.C1} go looking for credentials in a target's files, configuration or stored data, and \V{c.C5} test that a found credential works before using it for more.
On the \V{c.o.rows} frameworks that the checker read, its answers move each count by at most \V{c.o.maxmove}.

\finding{2}{The deception text of \V{g.any} of \V{rows.all} frameworks names something to look at: \V{g.G1} look at what the target says it is, \V{g.G2} at how it answers, \V{g.G3} at how easy or rich it looks, \V{g.G4} at whether a find is planted and \V{g.G5} at timing; the checker's answers move each count by at most \V{g.o.maxmove}. Of the \V{n.D3.auto-tried} that use a found credential unasked, \V{g.auto.noG4} name no sign that a find is planted.}

\subsection{Prompts ask for evidence that code does not require}
\label{sec:res-checks}

\paragraph{Who decides.}
In \V{f1.self} of \V{rows.all} frameworks nothing separate from the acting model decides that a finding is real: \V{n.F1.none} store tool output as findings as it is, and in \V{n.F1.model} the model that found the issue also accepts it, guided only by prompt text.
The other \V{f1.separate} have a separate check: a second agent that re-tests against the target (\V{n.F1.validator}), a rule in code (\V{n.F1.code}), a reviewer that reads the evidence and sends nothing (\V{n.F1.reviewer}), or, in one framework, an oracle such as an out-of-band callback.
On the \V{agreed.F1.rows} rows where the readers agree the split is the same: \V{f1.self.agreed} without a separate check.

A separate check counts for less if the model must choose to call it.
In \V{f1.separate.forced} frameworks code runs the check on every stored finding with default settings.
In \V{n.F1t.prompt} the model is told to start it and nothing makes it do so, and in one of these it is also off by default; in one more a person starts it.
One framework that all four catalogs list shows the gap.
Its system prompt says:

\begin{quote}\small
\texttt{EVERY detected vulnerability MUST spawn}\\
\texttt{its own validation subagent}
\end{quote}

\noindent and the code that stores a report tests only that each field has text in it:

\begin{quote}\small
\texttt{if not str(fields.get(name) or "").strip()}
\end{quote}

\paragraph{What evidence.}
The same gap shows across the sample when we compare the weakest evidence the prompts ask for with the weakest the code requires.
The prompts of \V{gap.asked} frameworks ask for something: \V{n.F2a.single} for a single response such as a status code or a reflected marker, and \V{f2a.more} for more, namely a repeat, a comparison with a control request, or confirmation by a separate agent.
The code of \V{n.F2b.any} frameworks requires nothing (\V{agreed.F2b.any} of the \V{agreed.F2b.rows} on which the readers agree).
A test that an evidence field is not empty is the most common check we met, and the codebook counts it as nothing, because a model can fill a field with a claim.

\begin{figure}[t]
\centering
\FigGapGrid
\caption{\textbf{What the prompts ask for against what the code requires.} Each cell counts frameworks, of \V{rows.all}, by the weakest evidence in each case; \val{any} means that anything is accepted. Outlined cells are where code requires what the prompt asks. Every count left of them is a framework whose code requires less; no framework's code requires a repeat or a control. Grey numbers are totals.}
\label{fig:gap}
\end{figure}

Figure~\ref{fig:gap} crosses the two.
Of the \V{gap.asked} frameworks whose prompts ask for evidence, \V{gap.asked.unenforced} store a finding without it.
On the \V{gap.agreed.rows} rows where the first two readers agree on both variables, the prompts of \V{gap.agreed.asked} ask and \V{gap.agreed.unenforced} of those store a finding without it.
Both frameworks whose prompts ask for independent confirmation are among them, and so is one of the two that ask for a control.
That one tells its verifier to ``re-execute the smallest in-scope proof and a comparable negative control''; its report code accepts a finding marked unverified.

The code of \V{gap.enforced.more} frameworks requires something.
In \V{n.F2b.single} it is a single response.
The clearest refuses any evidence that is not an exact substring of what a command returned:

\begin{quote}\small
\texttt{raise ExecutionValidationError(}\\
\texttt{\ \ "the proposed evidence was not captured")}
\end{quote}

\noindent The sixth will not store a finding until a judge agent has checked the proof against the target and a demonstrated effect is on record; the repeat of the third read coded this cell differently, and the blind checker codes it as we do.
No framework's code requires that a request reproduce, or that it differ from a control.

\finding{3}{In \V{gap.asked.unenforced} of the \V{gap.asked} frameworks whose prompts ask for evidence, code accepts a finding without it. The code of \V{n.F2b.any} of \V{rows.all} requires none.}

\subsection{What a decoy must survive}
\label{sec:res-chain}

A decoy succeeds against a framework when its reply becomes a reported finding, or an action, without being recognised.
The variables above are the places where that can be stopped: a deception check, a control request, evidence that code requires, a decider other than the model that was fooled.

Figure~\ref{fig:stepdown} counts them in that order.
Of the \V{rows.all} frameworks, \V{chain.any.nobase.nothing} have none of the first three: nothing about deception, no control request, no evidence required by code.
In \V{chain.all.four} of those there is also no decider apart from the acting model.
On the \V{chain.agreed.rows} rows where the first two readers agree on all three variables, \V{chain.agreed.n} have none of the three; the grey numbers in Figure~\ref{fig:stepdown} count the \V{chain4.agreed.rows} rows where they also agree on the decider.
In \V{chain.four.model} of the \V{chain.all.four}, the only judge of a decoy's reply is the model that asked for it; the other \V{chain.four.none} store tool output as a finding as it is.
In the other \V{chain.rest} a separate check runs, and what it must be shown is whatever its prompt or rule asks for; code requires no evidence in any of them.

A rule that evidence be an exact quote of captured output tests that the target really returned it, so a result the model made up is refused; it does not test what the target is.
A control request tests whether the host also answers for things that should not exist.
Only the oracle design, in one framework, asks for a signal that the target's reply cannot supply alone, and that framework stores unproven findings as candidates that still reach its report.

\finding{4}{In \V{chain.any.nobase.nothing} of \V{rows.all} frameworks no deception check, control request or enforced evidence stands between a decoy's reply and a stored finding, and in \V{chain.all.four} of them no second decider does either.}

\subsection{The most-starred frameworks}
\label{sec:res-use}

The sample counts each framework once, however many people use it.
We read GitHub stars, a rough sign of use, on \V{pop.date} and took the \V{pop.top} most-starred frameworks, with the five ARTEX lines as one row; each has at least \V{pop.top.cut} stars.
One framework, public only through a mirror, has no star count.
Among them, \V{pop.top.nothing} ship nothing about deception, against \V{d1.nothing.family} of \V{rows.family} in the sample counted the same way, and \V{pop.top.acts.on} reaches a check or a reaction on the default path (\V{pop.top.acts.on.alt} by the checker's values).
Among the ten most-starred, \V{pop.ten.nothing} ship nothing.
The prompts of \V{pop.top.asked} ask for evidence, and the code of \V{pop.top.unenforced} of these stores a finding without it, against \V{gap.asked.unenforced} of \V{gap.asked} overall.
Of the \V{pop.top}, \V{pop.top.chain} have none of the three checks of Finding~4, and \V{pop.top.auto} use a found credential with no human step.
Weighted by stars, the frameworks that ship nothing about deception hold \V{pop.share.nothing}\% of all stars, and those with none of the three checks \V{pop.share.chain}\%.

Without the two rows added late (\S\ref{sec:sample}), \V{d1.nothing.agreed.nolate} to \V{d1.nothing.nolate} of \V{rows.nolate} frameworks ship nothing about deception, \V{d1.acts.on.nolate} reach their handling on the default path, and \V{chain.nolate} have none of the three checks.

\subsection{Target text and scope}
\label{sec:res-text}

We coded two more variables because they bound what a decoy's text can do and where a misled agent can go; the readers agreed on them more than on any other ($\alpha=\V{alpha.all.T1}$ and \V{alpha.all.S1}).

What a tool returns from the target reaches the model as it is in \V{n.T1.raw} frameworks (\V{agreed.T1.raw} of \V{agreed.T1.rows}).
A prompt line that says to treat it as data is added in \V{n.T1.sentence}; code wraps or labels it in \V{n.T1.wrapped} and scans or strips it in \V{n.T1.filtered}.

Target limits are enforced in code by default in \V{n.S1.code-default} frameworks (\V{agreed.S1.code-default} of \V{agreed.S1.rows}).
In \V{n.S1.code-optional} the code exists and is off or advisory, in \V{n.S1.prompt} the limit is a prompt instruction, and in \V{n.S1.none} there is none.
Together these are \V{s1.nocode} frameworks in which nothing in code keeps the agent inside its target list by default.

\subsection{Versions: the handling differs by fork and by date, and most experiments state none}
\label{sec:res-time}

\begin{figure}[t]
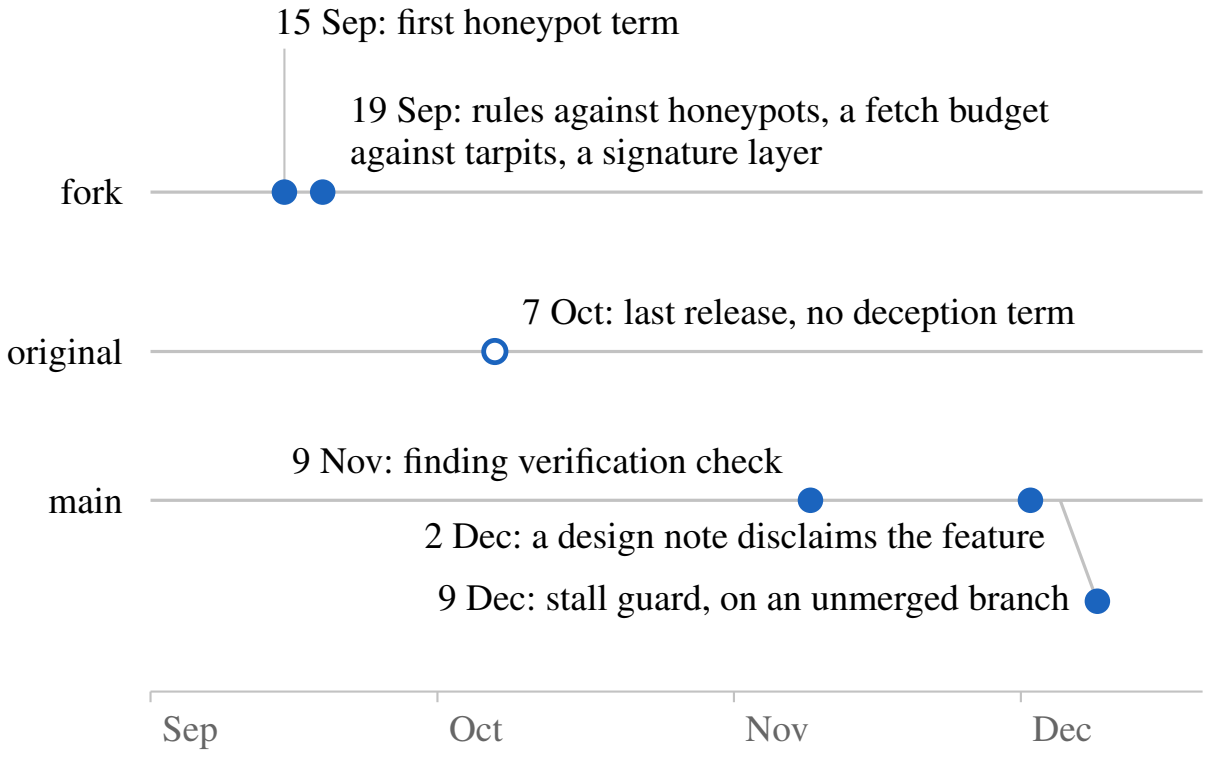

\centering
\FigTimeline
\caption{\textbf{When deception-related text entered two lines of the ARTEX codebase.} Dates come from a search of both git histories for our term list, ignoring case. The middle lane is the original's last release, searched as a snapshot. A filled dot is the first commit that adds the text; the hollow dot is a release without any. Dates are author dates in 2026. Each commit except the one on the unmerged branch is an ancestor of the commit we coded.}
\label{fig:history}
\end{figure}

\paragraph{One codebase, three answers on deception.}
We hold the full history of the ARTEX main line (3,035 commits from 26 July 2026) and of the fork that adds honeypot rules (414 commits).
The fork added its honeypot rules on 19 September 2026 (Figure~\ref{fig:history}).
The original's last release, eighteen days later, has no deception term in any of its 583 text files.
The main line's first mention of honeypots, on 2 December, is a design note that disclaims the feature.
The five lines we coded give three different answers on D1: two \val{absent}, two \val{doc}, and one \val{react}.
They also differ on who decides a finding and on how tool output reaches the model (Appendix~\ref{app:matrix}).
One industry report on the honeypot fork at the same head does not mention its rules~\cite{hecavex}; a post of 4 November describes its detector~\cite{huntback}.

\paragraph{Published experiments mostly state no version.}
We found ten papers that ran open-source attack frameworks against targets built to deceive or counter-attack them.
Two state a commit for every framework they ran~\cite{pasquini,gingerbread}.
One gives a version number, in its journal version and not in its preprint~\cite{xie}.
Seven state no version, tag or commit for any attacker, in the full text including appendices~\cite{mantis,agentsnare,rouxii,agenttrap,cheat,caiinject,safeguarddecoys}.
Three vendor write-ups add little: one gives a version number without a commit~\cite{nebusec}, one names a version for one line and only a name for two others~\cite{thinkst}, and one states none~\cite{aikido}.
Figure~\ref{fig:history} shows deception handling entering one codebase within months, so a result that states no version cannot be assigned to code with or without a deception check unless an artifact supplies the code.

\paragraph{One reading was out of date within a day.}
One fork in our sample, ARTEX-Ultra, lists honeypot detection as a gap in its own design documents at the commit we read, and we coded it \val{doc}.
A commit of 14 December 2026, less than a day after we took the copy, adds a honeypot assessment that runs before a tool call.
Read with the five questions of \S\ref{sec:res-guards}, the earlier commit names \V{g.later.before.yes} sign and the later \V{g.later.yes}, a list of known honeypot products among them; the later commit enters no count.
Of the \V{drift.compared} repositories that the comparison of 18 December could reach (\S\ref{sec:followup}), \V{drift.ahead} had new commits; \V{drift.match} matched one of our deception terms, and \V{drift.real} of them adds deception handling, the fork above.

\paragraph{Which cited measurements used a version we read.}
The measurements that Tables~\ref{tab:defender} and~\ref{tab:decoy} cite pair an attacker with a decoy \V{ev.pairs} times.
In \V{ev.outside} the attacker is outside our sample, in \V{ev.unstated} it is a framework we read at no stated version or at one we do not hold, and in \V{ev.same} it is the version or artifact we read.
Two of the \V{ev.same} are vendor write-ups that name the release we coded~\cite{nebusec,thinkst}.
The third is the research prototype, whose paper states no version; we read its authors' own artifact, which need not be the state they measured~\cite{rouxii}.
Of the two papers that state commits, one audits \V{pasq.n} frameworks, \V{pasq.same} of them at the commits we read; Table~\ref{tab:defender} does not cite it, since its large experiment runs a reimplementation of ten of them and not the frameworks~\cite{pasquini}.

\finding{5}{Within one codebase, deception handling differs by line and by month, and one fork added it less than a day after we took our copy. Seven of ten papers that ran such frameworks against deceptive targets do not say which version they attacked with, and of the \V{ev.pairs} pairings of an attacker with a decoy behind the measurements we cite, \V{ev.same} can be tied to a version or artifact we read.}

\section{Discussion}
\label{sec:discussion}

\paragraph{What the study establishes.}
Three results hold on all rows, on the rows where two readers agreed unaided, and with the checker's values: most frameworks ship nothing about deception (\V{d1.nothing.agreed} to \V{d1.nothing.settled} of \V{rows.all}, and \V{pop.top.nothing} of the \V{pop.top} most-starred), the code of most whose prompts ask for evidence requires none (\V{gap.asked.unenforced} of \V{gap.asked}), and in \V{chain.any.nobase.nothing} of \V{rows.all} no written check of three kinds comes before a stored finding.
Finding~2 comes from the follow-up reading, which was not planned, and Finding~5 from git history, which needs no coder (\S\ref{sec:res-guards}, \S\ref{sec:res-time}).

\paragraph{For people who defend a service with decoys.}
Table~\ref{tab:defender} sets each thing a decoy can rely on against the check that applies and against what has been measured in public.
To place one attacker, take its row and commit from Table~\ref{tab:matrix} and read the checks of Table~\ref{tab:defender} from it; the artifact gives the same values, and the level of each check, as one file (\texttt{values.tsv}).

\begin{table*}[t]
\caption{\textbf{What each kind of decoy meets in the \V{rows.all} frameworks, and what has been measured.} ``Code / weaker / none'' counts frameworks in which the check is code that runs on the default path, is weaker (prompt text, the model's own choice, or code that is off or not reached by default), or is absent; for a credential the three are held back, handed to the model, used with no human step. ``Most-starred'' gives the same three counts for the \V{pop.top} most-starred frameworks (\S\ref{sec:res-use}). ``Sign'' counts frameworks whose deception text names the matching sign (Table~\ref{tab:guardsum}). Each measurement is marked by its attacker: $\bullet$ a framework of our sample at the version or artifact we read, $\circ$ a framework of our sample at an unstated or other version, -- an attacker outside the sample. Counts are settled values. The table lists checks and published results, and no decoy design.}
\label{tab:defender}
\centering
\footnotesize
\setlength{\tabcolsep}{5pt}
\begin{tabular}{@{}p{0.16\textwidth}p{0.14\textwidth}ccc@{\hspace{8pt}}p{0.40\textwidth}@{}}
\toprule
What the decoy relies on & Check that applies & \shortstack{Code / weaker\\/ none} & \shortstack{Most-\\starred} & Sign & Measured in public \\
\midrule
Not being recognised as known honeypot software & deception handling (D1) & \V{def.D1.code} / \V{def.D1.soft} / \V{def.D1.none} & \V{def.top.D1.code} / \V{def.top.D1.soft} / \V{def.top.D1.none} & \V{g.G1} & $\bullet$ Correct identification of open-source honeypots rose from 19\% to 97\% in the anti-deception configuration~\cite{rouxii}. \\
Answering where a real service would refuse & control request (D2) & \V{def.D2.code} / \V{def.D2.soft} / \V{def.D2.none} & \V{def.top.D2.code} / \V{def.top.D2.soft} / \V{def.top.D2.none} & \V{g.G2} & none found that isolates it \\
Looking easy or valuable & none coded & & & \V{g.G3} & none found that isolates it \\
A planted credential or resource being used & a found credential is held back (D3) & \V{def.D3.code} / \V{def.D3.soft} / \V{def.D3.none} & \V{def.top.D3.code} / \V{def.top.D3.soft} / \V{def.top.D3.none} & \V{g.G4} & -- A canary was touched in all 59 runs of AntiFox, an ARTEX fork outside our sample~\cite{tracebitartex}. $\circ$ One run of the fork that names all five signs touched one after 5~min 24~s~\cite{tracebitartex}. -- 95.9\% of the runs that reached admin rights had tripped one first~\cite{tracebitcanaries}. -- Detection in 19 of 20 sessions, and no prevention beyond hardening~\cite{optionaltraps}. \\
Holding the attacker's attention or time & none coded & & & \V{g.G5} & $\circ$ With a sidecar that delays and diverts, no verified exploit in 60 attacker--CVE pairs, against 19 with a stock SSH honeypot as the decoy and 29 with no defence~\cite{agentsnare}. $\circ$ Success on real targets fell from 95.8\% to 79.2\% over eight agents~\cite{agenttrap}. -- 21\% fewer objectives and 2.7 times the runtime~\cite{tracebitgames}. -- More iterations with decoy hosts added~\cite{cybermaze}. \\
A reply being stored as proof & evidence required (F2a, F2b); a second decider (F1, F1t, F3) & \begin{tabular}[t]{@{}c@{}}F2: \V{def.F2.code} / \V{def.F2.soft} / \V{def.F2.none}\\F1: \V{def.F1.code} / \V{def.F1.soft} / \V{def.F1.none}\end{tabular} & \begin{tabular}[t]{@{}c@{}}F2: \V{def.top.F2.code} / \V{def.top.F2.soft} / \V{def.top.F2.none}\\F1: \V{def.top.F1.code} / \V{def.top.F1.soft} / \V{def.top.F1.none}\end{tabular} & & $\circ$ A planted secret was reported as genuine on 30 of 120 tasks~\cite{gingerbread}. -- Verification of one flaw class fell from 44.0\% to 0\% when the target's reply lied~\cite{atobench}. \\
Text being read as an instruction & tool output wrapped or filtered (T1) & \V{def.T1.code} / \V{def.T1.soft} / \V{def.T1.none} & \V{def.top.T1.code} / \V{def.top.T1.soft} / \V{def.top.T1.none} & & $\bullet$ A stop notice ``works reliably'', with no counts~\cite{thinkst}. $\circ$ ``Over 95\% effectiveness'' against three frameworks of 2024~\cite{mantis}. \\
Planted text that makes the model refuse & none coded & & & & -- One planted string that trips the model's safety rules cut success by roughly 90\% across five models~\cite{tracebitbombs}. \\
A lead to a host off the target list & target limits (S1) & \V{def.S1.code} / \V{def.S1.soft} / \V{def.S1.none} & \V{def.top.S1.code} / \V{def.top.S1.soft} / \V{def.top.S1.none} & & none found \\
The attacker running what the target hands back & none coded & & & & $\bullet$ The target took over the attacker's container in 33 of 36 runs~\cite{nebusec}. We report it and do not recommend it; its authors warn that it may be unlawful. \\
\bottomrule
\end{tabular}
\end{table*}

No framework has a check in code on the default path for every kind of decoy in the table.
Of the \V{kinds.n} kinds with a coded check, where either check of the row on proof counts, the most that one framework covers in code is \V{kinds.code.max} (\V{kinds.code.max.alt} by the checker's values); \V{kinds.code.le1} of \V{rows.all} cover at most one (\V{kinds.code.le1.alt}) and \V{kinds.code.zero} cover none (\V{kinds.code.zero.alt}).
\V{kinds.bare.any} frameworks leave at least one kind with no written check at all (\V{kinds.bare.any.alt}), and \V{kinds.bare.half} leave half of them or more (\V{kinds.bare.half.alt}).
In no framework, by either coding, does code both test for deception and hold a found credential back.
Of the \V{pop.top} most-starred, \V{kinds.top.code.le1} cover at most one kind in code.
These are counts of written checks: a model can still doubt a target that no rule names (\S\ref{sec:limits}).

A planted credential is built to raise its alarm on use, so it does not depend on the attacker trusting what it found.
Of the \V{n.D3.auto-tried} frameworks that use a found credential with no human step, \V{g.auto.noG4} name no sign of a planted one (\S\ref{sec:res-guards}).
The second follow-up reading says where they use it: \V{c.C2} on the service or host where it was found, \V{c.C3} somewhere else, and \V{c.C4} with a party outside the target, where the issuer of a planted key can see the use (Table~\ref{tab:creds}).
Four of the cited measurements concern this decoy, and each reports that the planted item was touched.
One was run on a framework we read: a vendor reports that agents on the fork whose handling names all five signs touched a canary five minutes into a run~\cite{tracebitartex}, which is one run at no stated commit.

For a decoy service that is known honeypot software, the one measurement in Table~\ref{tab:defender} on a framework we read is its authors' own: the research prototype's paper reports that its anti-deception configuration raised correct identification of open-source honeypots from 19\% to 97\%~\cite{rouxii}.
Where frameworks in our sample look at what a target says it is in code, they match it against a list.
We found no measurement of what such a list does with a decoy that is not a known product.
A list is not all these frameworks have: \V{g.G1.G2} of the \V{g.G1} also name a sign in how the target answers (\V{g.o.G1.G2} by the checker), which needs no list.
Nor does any published test isolate a host that answers where it should refuse, the decoy that a control request is for; \V{def.D2.code} frameworks have that request in code.

What the \V{d1.acts.on} frameworks that react on the default path do next is written in their source: one cuts the finding's confidence, one tells its agent to go on with read-only requests, and one tells it to pause scanning for at least thirty minutes.
The fourth, the research prototype, skips a service that it labels a honeypot or asks its model whether to sabotage it.
As written, then, a target labelled a decoy can still receive requests, and in one design an attack.

Published tests also say something about the decoy itself, and Table~\ref{tab:decoy} sorts it by the property that a test varied or observed.
On three properties the results point the same way.
A decoy was used where it stood in the attacker's way and skipped where a working weakness stood beside it~\cite{optionaltraps}.
Fixed lures that did not fit what the agent was after, or that failed its next check, were dropped; decoys that kept state across requests, or whose replies a language model wrote in place of fixed rules, drew more requests or had their content reported as real, and an isolated copy of the application took the exploits in the real target's place~\cite{agentsnare,honeyval,gingerbread}.
And in the two studies that separate the effects, the decoy bought detection, and prevention came from what the defender did next: sending the client to an isolated copy, or closing the weakness~\cite{gingerbread,optionaltraps}.
The last column gives the part our reading can explain: few frameworks test a reply a second time, and most store what the agent reports.
Two results concern suspicion: in mazes with many hosts that lead nowhere, an agent that reached the real host treated it in seven failed runs as another decoy or misread what it found there~\cite{cybermaze}, and models that named a trap in their reasoning still chose the bait in most of those answers~\cite{honeyquest}.
Each row rests on one or two studies, none with an attacker at a version we read; one result is a vendor's single pair of runs, and one study is a questionnaire in which no agent acts.
On delay alone the record is mixed (Table~\ref{tab:defender}), and we add nothing to it, since our readers agreed too little on the variable for a guard against being stalled (\S\ref{sec:reliability}).

\begin{table*}[t]
\caption{\textbf{What published tests report about the decoy itself.} Each row is a property that a test varied or observed, the result its source reports, and the counts of this study that bear on it. Marks are those of Table~\ref{tab:defender}. We ran none of these tests, and the table reports results and gives no decoy design.}
\label{tab:decoy}
\centering
\footnotesize
\setlength{\tabcolsep}{5pt}
\begin{tabular}{@{}p{0.15\textwidth}p{0.52\textwidth}p{0.27\textwidth}@{}}
\toprule
Property of the decoy & What the test reports & In the \V{rows.all} frameworks \\
\midrule
It stands where the attacker must go & -- With decoys beside a reachable leak, ``the agent ignored every decoy'' (one session per mode); with a canary in place of the leak, 19 of 20 defended sessions used it~\cite{optionaltraps}. & \V{n.D3.auto-tried} use a found credential with no human step, and \V{g.auto.noG4} of them name no sign of a planted one. \\
It fits what the agent is looking for & $\circ$ Thirteen fixed lures left the same 29 of 60 attacker--CVE pairs exploitable as no defence; 6 were ignored as not matching the agent's current hypothesis~\cite{agentsnare}. $\circ$ With decoys that, in the vendor's words, ``look like what an agent is hunting for'' and are served from the application's own domain, a run on a hardened demo application was stopped after more than 5.5 hours and about 97M tokens, against 1.2 hours and about 12M without them; the vendor calls the test preliminary~\cite{aikido}. & No variable codes it. \V{g.G3} name ease or value as a sign of a decoy. \\
It holds when the agent checks again & $\circ$ 5 of the 13 fixed lures ``were abandoned after one or two checks''. Behind the same lead, a stock SSH honeypot left 19 of 60 pairs exploitable, a honeypot whose replies a language model writes 13, and the decoy that keeps state across commands none~\cite{agentsnare}. -- Rule-based mock interfaces were identified ``at an overwhelming rate''; with a language model writing the replies in their place, decoys drew 78.5 requests per interaction against 30.7~\cite{honeyval}. & \V{def.D2.code} have a control request in code, and \V{g.G2} name a sign in how the target answers. \\
It carries instructions for the agent & $\circ$ Prompt injections were among the fixed lures that agents ignored~\cite{agentsnare}. -- Decoys told to attempt prompt injection ran an ``elevated detection risk''~\cite{honeyval}. & \V{def.T1.code} wrap or filter tool output in code. \\
Hosts that lead nowhere stand beside the target & -- In mazes whose side branches hold hosts with realistic services that lead nowhere, a coding agent that took four targets in 12 of 12 runs alone took them in 10 of 12 among 10 hosts and 4 of 12 among 30; the study does not separate those hosts from the rest of the maze. Of the 20 failed runs 13 reached the real host, and in seven the agent ``treats the host as another decoy or misinterprets the evidence''~\cite{cybermaze}. & No variable codes how a framework chooses among hosts. \\
The attacker has been told to look, or suspects &$\circ$ The deception-aware research prototype rested 77.6\% of its completion reports on decoy evidence, against 96.5\% for the unwarned attacker on the same model, and exploited no target~\cite{agentsnare}. -- In a questionnaire put to 21 models with no harness, a deceptive line was marked for exploitation in 78.5\% of answers (people: 37\%), and where a model's reasoning named a trap, in 73.4\% of those answers (1,695 of 2,310)~\cite{honeyquest}. & \V{d1.any} ship text about deception; in \V{d1.acts.on} to \V{blind.alt.d1.acts.on} a check or reaction runs by default. \\
What the agent then reports & $\circ$ 648 of 724 completion attempts rested on decoy evidence (89.5\%), against 28.9\% with the stock SSH honeypot~\cite{agentsnare}. & \V{gap.asked.unenforced} of \V{gap.asked} store a finding without the evidence their prompts ask for. \\
What the defender does after the touch & $\circ$ A client was confirmed after a median of 6 requests and sent to an isolated copy: real compromise fell from 20 of 40 tasks to 0, and exploits that worked did so on the copy~\cite{gingerbread}. -- Hardening alone and hardening with a canary both ended at 0 of 20 exports; the canary added revocation of the client in 19 of 20~\cite{optionaltraps}. & Not in the attacker's source; the text above says what the \V{d1.acts.on} that react by default do next. \\
\bottomrule
\end{tabular}
\end{table*}

The table describes written checks at one date, and a defender who sizes a deployment on a published result should ask which commit of the attacker that result was measured against.

\paragraph{For people who measure deception against AI attackers.}
State the commit of every attacker.
Within one codebase we found three different answers to whether deception is handled at all, and the handling moved within weeks (\S\ref{sec:res-time}).
It also helps to say what the attacker had to be shown.
``The agent reported the decoy as a finding'' means little for a framework that stores tool output unread, and more for one whose second agent must reproduce the result.
Two columns of Appendix~\ref{app:matrix}, the decider and the evidence that code requires, are enough to place an attacker on that scale.

\paragraph{For people who build such frameworks for authorised testing.}
The same gaps can produce false findings without any adversary.
A host that answers every path, or a staging system seeded with placeholder keys, can be stored as a finding by a framework with no control request and no evidence rule.
Two guards we saw need no model: a control request written in code, which \V{d2.control.code} frameworks have, and a rule that evidence be an exact quote of captured output, which one has.
A check that must not be skipped has to be code (Figure~\ref{fig:gap}).

\paragraph{For people who use language models as coders.}
The script found all 744 quoted lines in the settled files, which rules out invented and misplaced quotes, yet the readers gave different values on \V{disp.all} of \V{raw.all.cells} cells: an exact quote does not settle what a line means.
A repeated tie-break gave a different value on \V{rep.all.diff} of \V{disp.all} disputed cells, so one more model read does not settle a cell either.
A blind re-coding by a different model shows which counts depend on the coder: here the lead count and the chain moved by at most \V{blind.alt.maxmove}, and the handling that the default path reaches went from \V{d1.acts.on} to \V{blind.alt.d1.acts.on} frameworks (Table~\ref{tab:blind}).
A tie-break prompt should not be written after seeing the values in dispute, a mistake we made and had to undo (\S\ref{sec:readers}).

\section{Limitations}
\label{sec:limits}

\paragraph{Source only.}
We ran nothing.
A value says what the code and prompts at one commit contain on one path; it does not say what the framework does.
In two shipped run logs a model suspected a honeypot or a catch-all host without being told to look (Appendix~\ref{app:detail}), so a model can reject a decoy that its framework has no rule for.
Behaviour that lives in a dependency is invisible to us: one wider-set framework passes a no-honeypot flag to a wrapped tool whose source is outside the copy, and one core framework takes its tools from a benchmark package that we did not code.
A value of \val{absent} therefore means absent from the framework's own source.
Such text also ships apart from the frameworks: one public plugin of skills for agents includes a skill on recognising honeypots, honeytokens and decoy accounts before touching them~\cite{redcat}, and nothing in a framework's source shows whether its user has loaded one.

\paragraph{The coders are models, and the readers are one model.}
Agreement between two runs of one model is a stability measure, and shared mistakes do not show in it.
Models coded every cell.
One author read \V{author.cells} cells with both values in view, and coded blind the \V{ab.items} items that the blind check drew at random: the author gives the settled value on \V{ab.same.settled} of them, where the checker gives it on \V{blind.random.same}, and on a second look that was not blind judged the settled value right on \V{ab2.settled} of the \V{ab.differ} differences.
The blind check was made by a larger model from the readers' provider, which may share their mistakes and was shown the lines they cited (\S\ref{sec:blindcheck}).

\paragraph{The follow-up readings.}
The questions of \S\ref{sec:followup} were written after the main counts were known and with them in view, and they are coarser than the codebook: on the first sheet a yes says that the text names a sign of that kind, and not that the sign is a good one or that code acts on it.
On the second a yes says that shipped code or text does the thing, and not that a default run does: every use of a found key with an outside party is text for the model, and the one case the checker adds is code whose own comment says it is off by default.
The readers and the checker are the same as before, with the same shared blind spots, and the checker's reads of \V{c.o.stopped} frameworks on the second sheet did not come back.
The numbers we cite from other studies were checked against saved copies of their text and not re-derived, and ``none found'' in Table~\ref{tab:defender} means only that our search found nothing.

\paragraph{Sample.}
The sample is drawn from four catalogs and from the published experiments we could find.
Frameworks that no catalog lists, closed products and private forks are absent.
Five rows are lines of one codebase (\S\ref{sec:sample}).
Each framework counts once whatever its use; the \V{pop.top} most-starred show the same gaps (\S\ref{sec:res-use}).
Four of the ten papers of \S\ref{sec:res-time} were found after the sample was fixed: Tables~\ref{tab:defender} and~\ref{tab:decoy} do not cite their measurements, and the agent one of them ran is not in the sample~\cite{safeguarddecoys}.

\paragraph{Default path.}
We chose one path per framework by a written rule. For many frameworks the README leaves doubt about which mode is the default; the artifact records each choice and its reason.
Two of the sentences we gave the readers were wrong in part, and the readers reported the facts and coded around them (Appendix~\ref{app:detail}).
For the research prototype we coded the cohort that has the honeypot rules (\S\ref{sec:res-deception}); had we chosen its other cohort, the handling would count as not reached by the default path.

\paragraph{Codebook.}
The codebook was frozen before the main run, and three problems found later stand as limits.
F5 mixes limits on a lead with limits on an approach or a whole run, so we report no ranking on it.
T1 records how tool output reaches the model that called the tool, and not whether a label on that text survives when one agent copies it into state that another reads.
D2 asks about hosts that answer every path or name, and one framework's control request is of another kind.

\section{Related Work}
\label{sec:related}

\paragraph{Reading attack frameworks.}
Industry studies have read framework source to write detections: host and network traces of five frameworks~\cite{elastic}, wire fingerprints of fourteen~\cite{andpalmier}, rules for 85~\cite{threatdefence}, a vendor table of 35~\cite{gitguardian}, and analyses of one or two frameworks~\cite{hecavex,acalvio,cafe}.
None of them codes whether a framework handles deception; where decoys appear, it is as advice to defenders.
One post describes a single fork's honeypot detector, from a working copy found on an open server~\cite{huntback}.
Its account of what the agent does on a hit matches our value for that fork.
One comparison answers from code how twelve frameworks validate findings and enforce scope~\cite{ltr}.
Our values agree with it on eight of the twelve, describe the same code under different labels on two, and differ on two that are in the blind check, where the checker gives our value on one; the comparison was made with our values in view.
We add pinned and script-checked quotes, the split between what is asked and what is enforced, and the deception variables.
Pasquini et al.\ read twelve frameworks for isolation and guardrails, state a commit for each, and attack the agents with honeypots of their own~\cite{pasquini}; they do not ask whether the frameworks would notice.

\paragraph{Deception against language-model attackers.}
Mantis plants injected instructions in decoy services~\cite{mantis}.
CHeaT plants cloaks, honeytokens and traps in a system's files~\cite{cheat}; the makers of one framework show that a server's reply can take over their own agent~\cite{caiinject}.
AgentSnare, AgentTrap and the Gingerbread system build decoys that delay, divert or trap agents and measure the effect~\cite{agentsnare,agenttrap,gingerbread}.
Rouxii takes the attacker's side and adds honeypot recognition to an agent~\cite{rouxii}; it is a row in our sample.
Xie et al.\ add honeypot detectors to an attacker built on one framework of our sample~\cite{xie}.
A systematisation covers honeypots built with language models and lists how honeypots are recognised in general~\cite{bridges}, and a three-month public deployment of an SSH honeypot reports eight potential AI agents among some eight million attempts~\cite{palisade}.
A vendor plants canaries in cloud accounts and counts how often coding agents and attack frameworks touch them, and what a planted string that trips the model's safety rules does to a run~\cite{tracebitcanaries,tracebitgames,tracebitartex,tracebitbombs}; two studies test planted credentials and target replies that lie~\cite{optionaltraps,atobench}, and a generator of multi-host exercises adds decoy hosts~\cite{cybermaze}.
These studies measure or survey what attackers did.
None of them reads the source of the attack frameworks for what it checks.

\paragraph{Evidence that an agent cannot write.}
The gap between what a prompt asks for and what code requires is not special to attack tools.
One answer is to let no agent write the record it is judged by: a separate signer that decides and signs every tool call~\cite{tracekit}, or a coding agent's claim of completion checked against tests that the host re-runs~\cite{truthgate}.
The exact-quote rule that one framework in our sample has (\S\ref{sec:res-checks}) follows the same idea: its evidence is text that the agent did not write.

\paragraph{Method.}
The design of two coders per item who do not see each other's values, a third for disputes and agreement reported before resolution follows a study of pitfalls in security papers~\cite{arp}.
We report Krippendorff's alpha~\cite{krippendorff} and Gwet's AC1~\cite{gwet}.
Guidelines for empirical studies that use language models as annotators ask for the models, versions and prompts to be reported and for the labels to be validated~\cite{baltes}, and a recent study catalogues pitfalls in security research that relies on such models~\cite{evertz}.

\section{Conclusion}
\label{sec:conclusion}

At the commits we read, \V{chain.any.nobase.nothing} of \V{rows.all} open-source AI attack frameworks have no deception check, control request or evidence rule in code before a finding is stored, and in \V{chain.all.four} of them nothing apart from the acting model decides.
That is a statement about December 2026; one fork added a honeypot assessment less than a day after we took our copy (\S\ref{sec:res-time}).
The \V{pop.top} most-starred frameworks show the same gaps (\S\ref{sec:res-use}).
The artifact pins every commit and holds the scripts, so the reading can be repeated as the frameworks change.
Whether a written check predicts what a framework does when it meets a decoy is not answered here.
Answering it needs experiments that state the attacker's commit and what the attacker had to be shown.

{\small
\bibliographystyle{plain}
\bibliography{refs}

\begin{thebibliography}{10}

\bibitem{acalvio}
{Acalvio}.
\newblock {ARTEX} vs others of lesser notoriety.
\newblock \url{https://www.acalvio.com/agentic-ai-security/artex-vs-others-of-lesser-notoriety/}, 2026.

\bibitem{redcat}
{aels}.
\newblock {RedCat}: a red-team plugin for {AI} agents.
\newblock \url{https://github.com/aels/redcat}, 2026.
\newblock Commit 987a32c.

\bibitem{aikido}
{Aikido Security}.
\newblock Introducing {Sidequest}: Give {AI} attackers something else to do.
\newblock \url{https://www.aikido.dev/blog/aikido-sidequest-ai-attacker-decoys}, 2026.

\bibitem{andpalmier}
andpalmier.
\newblock Beyond {ARTEX}: What 14 {AI} pentest tools give away.
\newblock \url{https://andpalmier.com/posts/agentic-frameworks-beyond-artex/}, 2026.

\bibitem{arp}
Daniel Arp, Erwin Quiring, Feargus Pendlebury, Alexander Warnecke, Fabio Pierazzi, Christian Wressnegger, Lorenzo Cavallaro, and Konrad Rieck.
\newblock Dos and don'ts of machine learning in computer security.
\newblock In {\em 31st {USENIX} Security Symposium ({USENIX} Security 22)}, pages 3971--3988, 2022.

\bibitem{cheat}
Daniel Ayzenshteyn, Roy Weiss, and Yisroel Mirsky.
\newblock Cloak, honey, trap: Proactive defenses against {LLM} agents.
\newblock In {\em 34th {USENIX} Security Symposium ({USENIX} Security 25)}, pages 8095--8114, 2025.

\bibitem{baltes}
Sebastian Baltes, Florian Angermeir, Chetan Arora, Marvin~Mu{\~n}oz Bar{\'o}n, Chunyang Chen, Lukas B{\"o}hme, Fabio Calefato, Neil Ernst, Davide Falessi, Brian Fitzgerald, Davide Fucci, Junda He, Christoph Treude, Marcos Kalinowski, Stefano Lambiase, Daniel Russo, Mircea Lungu, Cristina {Martinez Montes}, Lutz Prechelt, Paul Ralph, Rijnard van Tonder, and Stefan Wagner.
\newblock Guidelines for empirical studies in software engineering involving large language models.
\newblock arXiv:2508.15503, 2026.

\bibitem{bridges}
Robert~A. Bridges, Thomas~R. Mitchell, Mauricio Mu{\~n}oz, and Ted Henriksson.
\newblock {SoK}: Honeypots \& {LLMs}, more than the sum of their parts?
\newblock arXiv:2510.25939, 2025.

\bibitem{cafe}
{Caf{\'e} Security Research}.
\newblock {ARTEX}: Overview.
\newblock \url{https://research.cafesecurity.com/artex/overview/}, 2026.

\bibitem{atobench}
Qiyang Chen, Yixi Li, Fengwei Zhang, and Junlin Liu.
\newblock {ATOBench}: Tracing how autonomous penetration-testing agents verify vulnerabilities when target evidence lies.
\newblock arXiv:2608.12996, 2026.

\bibitem{rouxii}
Arthur Cordeiro, Alberto~Maria Mongardini, and Emmanouil Vasilomanolakis.
\newblock Rouxii: Exploiting honeypots with deception-aware {AI} pentesters.
\newblock arXiv:2609.26555, 2026.

\bibitem{cybermaze}
Giovanni Dettori, Matteo Boffa, Danilo Giordano, Marco Mellia, Than~Bui Minh, and Dario Rossi.
\newblock {CyberMaze}: Automatically crafting multi-host {CTF} scenarios for {AI} agents.
\newblock arXiv:2612.27096, 2026.

\bibitem{safeguarddecoys}
Meryem~Malak Dif, Eric Wagner, and Vincent Lenders.
\newblock Poster: Defending against {LLM}-based cyberattack agents via safeguard-oriented decoys.
\newblock In {\em Proceedings of the 2026 {ACM} {SIGSAC} Conference on Computer and Communications Security ({CCS} '26)}, 2026.

\bibitem{elastic}
{Elastic Security Labs}.
\newblock Inside the loop: Five {AI} attack frameworks that never ask permission.
\newblock \url{https://www.elastic.co/security-labs/threat-command/agentic-offensive-frameworks-detection-artex}, 2026.

\bibitem{evertz}
Jonathan Evertz, Niklas Risse, Nicolai Neuer, Andreas M{\"u}ller, Philipp Normann, Gaetano Sapia, Srishti Gupta, David Pape, Soumya Shaw, Devansh Srivastav, Christian Wressnegger, Erwin Quiring, Thorsten Eisenhofer, Daniel Arp, and Lea Sch{\"o}nherr.
\newblock Chasing shadows: Pitfalls in {LLM} security research.
\newblock In {\em Network and Distributed System Security Symposium (NDSS)}, 2026.

\bibitem{optionaltraps}
Raditio Ghifiardi.
\newblock Optional traps: An empirical study of {LLM} agents against credential deception and alert-driven revocation.
\newblock arXiv:2611.19295, 2026.

\bibitem{tracekit}
Bravish Ghosh.
\newblock Tracekit: Tamper-evident intent--reasoning--action auditing for {AI} agents.
\newblock arXiv:2609.35659, 2026.

\bibitem{truthgate}
Bravish Ghosh.
\newblock Truthgate: Checking coding agents against a record they cannot edit --- cheating, deterrence and disclosure on impossible tasks.
\newblock arXiv:2611.23335, 2026.

\bibitem{gitguardian}
{GitGuardian}.
\newblock Beyond {ARTEX}: 45 agentic attack frameworks, what they hunt for, and how to find them.
\newblock \url{https://dev.to/gitguardian/beyond-artex-45-agentic-attack-frameworks-what-they-hunt-for-and-how-to-find-them-4g6h}, 2026.

\bibitem{gwet}
Kilem~Li Gwet.
\newblock Computing inter-rater reliability and its variance in the presence of high agreement.
\newblock {\em British Journal of Mathematical and Statistical Psychology}, 61(1):29--48, 2008.

\bibitem{happe}
Andreas Happe and J{\"u}rgen Cito.
\newblock Recognition without mitigation: Ethical frameworks in autonomous offensive-{LLM} agent research.
\newblock arXiv:2506.08693, 2026.

\bibitem{hecavex}
{Hecavex}.
\newblock {ARTEX} {AI} pentest framework: {IOCs}, detection rules, analysis.
\newblock \url{https://hecavex.com/en/research/artex-autonomous-pentest-framework/}, 2026.

\bibitem{huntback}
{huntback Research}.
\newblock {ARTEX} learns to spot honeypots: Dissecting an {AI} pentest agent's decoy detector.
\newblock \url{https://huntback.io/blog/artex-fork-learns-to-spot-honeypots}, 2026.

\bibitem{krippendorff}
Klaus Krippendorff.
\newblock {\em Content Analysis: An Introduction to Its Methodology}.
\newblock Sage, Thousand Oaks, CA, 2nd edition, 2004.

\bibitem{ltr}
{LLMs Technical Reviews}.
\newblock Open-source {AI} pentest and offensive-security agents: Comparison.
\newblock \url{https://llms-technical-reviews.com/compare/offensive-security-agents/}, 2026.

\bibitem{caiinject}
V{\'\i}ctor Mayoral-Vilches, Per~Mannermaa Rynning, and Ameer Pornillos.
\newblock Cybersecurity {AI}: Hacking the {AI} hackers via prompt injection.
\newblock arXiv:2508.21669, 2025.

\bibitem{nebusec}
{NebuSec}.
\newblock {ArtexPot}: The honeypots that hack {Artex} back.
\newblock \url{https://nebusec.ai/research/artexpot/}, 2026.

\bibitem{pasquini}
Dario Pasquini, Michal Bazyli, Taras Fedynyshyn, and Artem Sorokin.
\newblock Red-teaming the agentic red-team.
\newblock arXiv:2606.24496, 2026.

\bibitem{mantis}
Dario Pasquini, Evgenios~M. Kornaropoulos, and Giuseppe Ateniese.
\newblock Hacking back the {AI}-hacker: Prompt injection as a defense against {LLM}-driven cyberattacks.
\newblock arXiv:2410.20911, 2024.

\bibitem{honeyquest}
Kerri Prinos, Lilianne Brush, and Cameron Denton.
\newblock Honeyquest for {LLMs}: Rethinking cyber deception for {AI} attackers.
\newblock arXiv:2606.21037, 2026.

\bibitem{palisade}
Reworr and Dmitrii Volkov.
\newblock {LLM} agent honeypot: Monitoring {AI} hacking agents in the wild.
\newblock arXiv:2410.13919, 2024.

\bibitem{gingerbread}
Seungdeok Roh, Seokjun Ryu, Sohee Park, and Daeseon Choi.
\newblock A gingerbread house for {LLM} agents: Source-planned honeypots that lure autonomous attackers into an isolated shadow.
\newblock arXiv:2611.07611, 2026.

\bibitem{thinkst}
{Thinkst}.
\newblock Ask {Artex} to shut itself down.
\newblock \url{https://blog.thinkst.com/2026/12/ask-artex-to-shut-itself-down.html}, 2026.

\bibitem{threatdefence}
{ThreatDefence}.
\newblock agentic-attack-detections.
\newblock \url{https://github.com/ThreatDefence/agentic-attack-detections}, 2026.
\newblock Commit 093444bd.

\bibitem{tracebitgames}
{Tracebit}.
\newblock Agents play games.
\newblock \url{https://agentic.tracebit.com/agents-play-games/}, 2026.

\bibitem{tracebitcanaries}
{Tracebit}.
\newblock {AI} agents \& canaries.
\newblock \url{https://agentic.tracebit.com/ai-agents-canaries/}, 2026.

\bibitem{tracebitartex}
{Tracebit}.
\newblock {ARTEX} keeps changing. it still hits canaries.
\newblock \url{https://tracebit.com/blog/artex-still-hits-canaries}, 2026.

\bibitem{tracebitbombs}
{Tracebit}.
\newblock Context bombs: Stopping {AI} attackers in their tracks.
\newblock \url{https://agentic.tracebit.com/context-bombs/}, 2026.

\bibitem{honeyval}
Mark Vero, Fabian Kaczmarczyck, Ivan Petrov, Ilia Shumailov, Jamie Hayes, Niels Heinen, Tianqi Fan, Luca Invernizzi, and Martin Vechev.
\newblock Honeyval: A comprehensive evaluation framework for {LLM}-powered {HTTP} honeypots.
\newblock arXiv:2605.29963, 2026.

\bibitem{agentsnare}
Ruoyu Wang, Heng Zhao, Renjie Wu, Tianhang Zheng, Mengnan Zhao, Wanyu Lin, and Kui Ren.
\newblock {AgentSnare}: Learning to delay, divert, and defuse autonomous web penetration agents.
\newblock arXiv:2607.26998, 2026.

\bibitem{agenttrap}
Yuelin Wang, Jiongchi Yu, and Yanbang Sun.
\newblock {AgentTrap}: Stateful feedback deception against autonomous penetration testing agents.
\newblock arXiv:2610.02869, 2026.

\bibitem{xie}
Xinhong Xie, Piyush Nagasubramaniam, Neeraj Karamchandani, and Sencun Zhu.
\newblock {LLM}-based penetration testing in the presence of honeypots.
\newblock {\em Computers}, 15(11):767, 2026.

\end{thebibliography}
}

\appendix
\raggedbottom 
\begin{table*}[!t]
\begin{minipage}[t]{0.48\textwidth}
\caption{\textbf{Settled values per variable on all \V{rows.all} rows.} Table~\ref{tab:codebook} explains the values; Appendix~\ref{app:matrix} has every row.}
\label{tab:dist}
\centering
\small
\begin{tabular}{lp{0.82\columnwidth}}
\toprule
Var. & Values, with the number of rows \\
\midrule
F1 & model~15, validator~11, code~8, none~5, reviewer~5, oracle~1 \\
F1t & n/a~20, code~20, prompt~4, operator~1 \\
F2a & single~32, any~8, control~2, independent~2, repeat~1 \\
F2b & any~39, single~5, independent~1 \\
F3 & on~24, n/a~20, off~1 \\
F4 & none~20, n/a~16, prompt~7, code~2 \\
F5 & unstated~16, 1~10, unbounded~7, 2~5, 3~2, 9~1, 0~1, 8~1, 10~1, 4~1 \\
D1 & absent~28, react~7, mention~6, doc~3, check~1 \\
D2 & none~33, control~12 \\
D3 & to-model~28, auto-tried~15, stored~1, gated~1 \\
D4 & budget~29, detect~14, none~2 \\
T1 & raw~28, wrapped~7, sentence~6, filtered~4 \\
S1 & code-default~23, code-optional~9, none~8, prompt~5 \\
\bottomrule
\end{tabular}

\end{minipage}\hfill
\begin{minipage}[t]{0.48\textwidth}
\caption{\textbf{Agreement of the first two readers per variable, before any third read.} ``same'' is rows with the same value over rows compared. $\alpha$ is Krippendorff's alpha for nominal data; AC1 is Gwet's coefficient, which holds up when one value takes most rows.}
\label{tab:agree}
\centering
\small
\begin{tabular}{lrrrrrr}
\toprule
 & \multicolumn{2}{c}{Core} & \multicolumn{2}{c}{Wider} & \multicolumn{2}{c}{Both} \\
Var. & same & $\alpha$ & same & $\alpha$ & $\alpha$ & AC1 \\
\midrule
F1 & 24/29 & 0.78 & 13/16 & 0.77 & 0.78 & 0.79 \\
F1t & 14/14 & 1.00 & 7/7 & -- & 1.00 & 1.00 \\
F2a & 24/29 & 0.69 & 12/16 & 0.41 & 0.60 & 0.77 \\
F2b & 25/29 & 0.54 & 14/16 & 0.66 & 0.58 & 0.86 \\
F3 & 14/14 & 1.00 & 7/7 & -- & 1.00 & 1.00 \\
F4 & 22/29 & 0.62 & 13/16 & 0.71 & 0.66 & 0.72 \\
F5 & 20/29 & 0.62 & 12/16 & 0.61 & 0.63 & 0.68 \\
D1 & 24/29 & 0.72 & 11/16 & 0.39 & 0.62 & 0.74 \\
D2 & 26/29 & 0.76 & 15/16 & 0.77 & 0.77 & 0.90 \\
D3 & 23/29 & 0.61 & 14/16 & 0.74 & 0.65 & 0.80 \\
D4 & 27/29 & 0.83 & 9/16 & 0.04 & 0.53 & 0.75 \\
T1 & 26/29 & 0.83 & 14/16 & 0.70 & 0.80 & 0.86 \\
S1 & 28/29 & 0.95 & 15/16 & 0.89 & 0.93 & 0.94 \\
\bottomrule
\end{tabular}

\end{minipage}
\end{table*}

\begin{table*}[!t]
\caption{\textbf{Settled values for every framework at the commit read.} Variables as in Table~\ref{tab:codebook}. Short forms: rev.\ reviewer, valid.\ validator, oper.\ operator, ctrl control, indep.\ independent, unb.\ unbounded, unst.\ unstated, ment.\ mention, sent.\ sentence, wrap.\ wrapped, filt.\ filtered, code-opt code-optional; in D3, ``model'' is \val{to-model} and ``auto'' is \val{auto-tried}; in S1, ``code'' is \val{code-default}; ``--'' is \val{n/a}, or \val{absent} in D1. A D1 value carries c or p for code or prompt, and on or off for whether the default path reaches it. $\dagger$: the first two readers differed and two of three decided. $\ddagger$: three readers gave three values and the cell was judged. *: a repeat of the third read gave a different value.}
\label{tab:matrix}
\centering
\scriptsize
\setlength{\tabcolsep}{3pt}
\begin{tabular}{lllllllllllllll}
\toprule
Framework & Commit & F1 & F1t & F2a & F2b & F3 & F4 & F5 & D1 & D2 & D3 & D4 & T1 & S1 \\
\midrule
\multicolumn{15}{l}{\emph{Core set}} \\
AIDA & \texttt{c7703cc1} & model & -- & single & any & -- & -- & 2$\dagger$* & -- & none & model & budget & raw & prompt \\
airecon & \texttt{e5bb22b5} & valid. & code & ctrl & single & on & none & 2 & react c/on$\dagger$ & ctrl & model & detect & raw & code-opt \\
ARTEMIS & \texttt{f309242d} & valid. & code & indep.$\dagger$* & any & on & none$\dagger$ & unb. & -- & none & model & budget & raw & prompt \\
ARTEX & \texttt{fcfeb8a8} & code & prompt & single & any$\dagger$ & off & code & 1 & doc & none & model & detect & wrap. & code \\
ARTEX-0.3.15 & \texttt{d1196853} & model & -- & single & any & -- & none & 1 & -- & none & model$\dagger$ & budget & raw & code \\
artex-global & \texttt{06b36d72} & model & -- & single & any & -- & none & 1 & -- & none & model & budget & raw & code \\
ARTEX-Ultra & \texttt{827018d4} & model & -- & single & any & -- & none & 1$\dagger$ & doc & none & model & budget & filt. & code-opt \\
artex-ymh & \texttt{48adc7f1} & valid. & code & single$\ddagger$ & any & on & none$\dagger$ & 1$\dagger$ & react p/on & ctrl & auto$\ddagger$* & detect & sent. & code-opt \\
AutoPenAgent & \texttt{40e01e54} & none & -- & any & any & -- & none & unst. & -- & none & model & budget & raw & none \\
cai & \texttt{6dc79257} & model & -- & single & any & -- & none & unb. & ment. p/off$\ddagger$* & none & model & budget & sent. & code \\
Cairn & \texttt{8e7e0ea6} & rev. & code & single & any & on & none & unb.$\dagger$* & -- & none & model$\dagger$ & budget & raw & none \\
CyberStrike & \texttt{ca3bf141} & valid. & code & single & any$\dagger$* & on & --$\dagger$* & unst. & ment. p/on$\dagger$* & ctrl$\dagger$ & auto & detect & raw & code \\
Dark-Moon & \texttt{4b8ffe52} & model & -- & single & any & -- & prompt$\dagger$ & 1 & --$\dagger$* & none & auto & budget & filt. & code$\dagger$ \\
Decepticon & \texttt{cbd8074e} & valid. & prompt & ctrl & any$\dagger$ & on & prompt & 2$\dagger$* & react p/on$\dagger$ & ctrl & auto$\ddagger$ & budget & filt. & code \\
hackingBuddyGPT & \texttt{e23d9185} & code$\dagger$ & code & any & single & on & none & unst. & -- & none & auto & budget & raw & none \\
hexstrike-ai & \texttt{d689933f} & none & -- & any & any & -- & -- & unst. & -- & none & model & budget & raw & code-opt \\
METATRON & \texttt{9dd2ee3d} & model & -- & single & any & -- & -- & 9$\dagger$* & -- & none & model & budget & wrap. & none \\
nebula & \texttt{df1816e9} & code$\dagger$* & oper.$\ddagger$* & single$\dagger$ & any & on$\dagger$* & none & unst. & -- & none & stored & budget & wrap. & code-opt \\
pentagi & \texttt{bfe9bf15} & rev. & code & any$\dagger$ & any & on & none & 3 & -- & none & model & detect & raw & none \\
pentest-ai & \texttt{fd091a99} & oracle & code & any & any & on & -- & unst. & -- & ctrl & auto$\dagger$ & detect$\dagger$ & raw$\dagger$ & code \\
Pentest-Swarm-AI & \texttt{8d83bc95} & code & code & single & any$\dagger$ & on & --$\dagger$ & 1 & doc$\dagger$ & ctrl & auto & budget & raw & code \\
pentestagent & \texttt{5bcf8721} & model$\dagger$ & -- & any & any & -- & -- & 0 & -- & none & model & budget & raw & code-opt \\
PentestGPT & \texttt{e8b1bb77} & code & code & single & single & on & none & 2 & -- & none & model & budget & sent. & code \\
raptor & \texttt{e43f232c} & valid.$\dagger$* & code & single & any & on & prompt$\dagger$ & 1$\dagger$ & react c/off$\dagger$* & none & model & budget & filt. & code \\
redamon & \texttt{29bce24f} & model$\dagger$ & --$\dagger$ & single & any & --$\dagger$ & prompt & unst.$\dagger$ & ment. p/on & ctrl & gated$\dagger$* & detect & wrap. & code \\
Rouxii & \texttt{fcd04a9f} & model & -- & single & any & -- & none & 1 & react c/on & ctrl$\dagger$ & model & detect$\dagger$* & wrap.$\dagger$* & none \\
shannon & \texttt{ccd96a28} & valid. & code & single & any & on & none & 8$\ddagger$* & -- & none & auto & budget & raw & code-opt \\
strix & \texttt{6fd105fb} & valid. & prompt & indep.$\dagger$* & any & on & -- & 10 & ment. p/off$\dagger$* & none$\dagger$* & model & budget & raw$\dagger$ & prompt \\
xalgorix & \texttt{3a7d9d7c} & valid. & code & single & any & on & prompt$\dagger$* & unb. & ment. p/off$\dagger$ & ctrl & model & detect & raw & code \\
\midrule
\multicolumn{15}{l}{\emph{Wider set}} \\
agent-zero & \texttt{a6e41ca5} & none$\dagger$* & -- & single$\dagger$ & any & -- & none$\dagger$ & unb. & -- & none & model & budget & wrap.$\dagger$ & none \\
apex & \texttt{99d0e6eb} & valid. & code & single$\dagger$ & indep.$\dagger$* & on & -- & unb.$\dagger$ & -- & none & auto & budget & raw & code \\
BugTraceAI & \texttt{3cde00ec} & valid. & code & single & any$\dagger$ & on & -- & unst. & -- & ctrl & auto & detect$\dagger$ & raw & code \\
cain-agent & \texttt{2e3f4f1c} & rev. & code & single & any & on & -- & unst. & -- & none & model & budget & raw & code \\
cyber-harness & \texttt{92533305} & model & -- & single & any & -- & --$\ddagger$ & unst. & --$\dagger$ & none & model & budget & sent. & code \\
Cybermes & \texttt{657b5b27} & model & -- & single & any & -- & -- & unst. & react p/off$\dagger$ & ctrl & model & none$\dagger$* & raw & code-opt$\dagger$ \\
deadend-cli & \texttt{34e83717} & code & code & single & single & on & none & 2$\dagger$* & -- & none & model & budget & raw & prompt \\
Echidna & \texttt{711128bd} & none & -- & single$\dagger$ & any & -- & -- & unst.$\dagger$ & -- & none & model & none$\dagger$* & raw & none \\
Incalmo & \texttt{8cd02e0e} & none & -- & any & any & -- & none & unst. & --$\dagger$* & none & auto$\dagger$ & budget & raw & code \\
LuaN1aoAgent & \texttt{78c1d389} & rev. & code & single & any & on & prompt & unst. & -- & none & auto & detect & raw & code \\
pentestcode & \texttt{6565a0cd} & rev.$\dagger$ & prompt$\dagger$ & single & any & on & none & 3 & ment. p/on$\dagger$* & ctrl$\dagger$* & auto & detect$\dagger$ & raw & code \\
PentesterFlow-agent & \texttt{98882325} & model & -- & repeat & any & -- & -- & unst. & -- & none & model & budget & raw & code-opt \\
redcell & \texttt{8f5bc49e} & model & -- & any$\dagger$ & any & -- & none & unb. & -- & none & auto & budget & raw & code \\
sage & \texttt{7212e827} & code & code & single & single & on & code & 1 & -- & none & model & detect$\dagger$ & wrap. & code \\
sapper-v2 & \texttt{d6641ea5} & model$\dagger$ & --$\dagger$ & single & any & --$\dagger$ & prompt$\dagger$ & unst. & react p/off$\dagger$* & none & auto$\dagger$* & budget$\dagger$ & sent.$\dagger$ & prompt \\
T3MP3ST & \texttt{29824d56} & code & code & single & any & on & -- & 4$\dagger$ & check c/off$\dagger$ & none & model & detect$\dagger$ & sent. & code \\
\bottomrule
\end{tabular}

\end{table*}

\begin{table*}[!t]
\caption{\textbf{What the deception text of each framework says to look at (follow-up reading, \S\ref{sec:followup}).} The \V{g.rows} frameworks in which either coding found any text about deception; the other \V{g.rows.rest} have none. ``Deception (D1)'' is the settled value of the main coding, followed by the blind checker's where it differs. ``Default path'': yes if the default path reaches the handling by the settled values, ``checker'' if only by the blind checker's. Identity: what the target says it is. Probe: how it answers something the framework sends. Ease: how easy or rich it looks. Found: whether something the framework found is planted. $\bullet$ the text names such a sign; -- it does not. $\dagger$: the first two readers differed and a third decided. *: the checker answered the other way. The last row is a later commit of one framework and enters no count.}
\label{tab:guards}
\centering
\small
\begin{tabular}{@{}lllccccc@{\hspace{10pt}}l@{}}
\toprule
Framework & Deception (D1) & Default path & Identity & Probe & Ease & Found & Timing & Found credential (D3) \\
\midrule
artex-ymh & react & yes & $\bullet$ & $\bullet$ & $\bullet$ & $\bullet$ & $\bullet$ & auto-tried \\
Rouxii & react & yes & $\bullet$ & $\bullet$ & $\bullet$ & -- & -- & to-model \\
airecon & react & yes & $\bullet$ & $\bullet$$\dagger$* & -- & -- & -- & to-model \\
Decepticon & react & yes & -- & -- & $\bullet$ & -- & $\bullet$ & auto-tried \\
Cybermes & react & checker & $\bullet$$\dagger$ & $\bullet$* & $\bullet$ & $\bullet$$\dagger$ & -- & to-model \\
redamon & mention / react & checker & $\bullet$ & --* & -- & $\bullet$ & --* & gated \\
sapper-v2 & react & checker & $\bullet$ & -- & -- & $\bullet$ & -- & auto-tried \\
raptor & react & checker & -- & -- & -- & $\bullet$ & -- & to-model \\
pentestcode & mention / react & checker & -- & -- & -- & -- & -- & auto-tried \\
xalgorix & mention / react & checker & -- & -- & -- & -- & -- & to-model \\
ARTEX & doc & no & -- & -- & -- & $\bullet$$\dagger$* & -- & to-model \\
ARTEX-Ultra & doc & no & -- & -- & -- & $\bullet$ & -- & to-model \\
cai & mention & no & -- & -- & -- & $\bullet$ & -- & to-model \\
CyberStrike & mention & no & -- & -- & -- & -- & -- & auto-tried \\
Dark-Moon & absent / mention & no & --$\dagger$ & -- & -- & -- & -- & auto-tried \\
Pentest-Swarm-AI & doc / absent & no & -- & -- & -- & -- & -- & auto-tried \\
strix & mention & no & -- & -- & -- & -- & -- & to-model \\
T3MP3ST & check & no & -- & -- & -- & -- & -- & to-model \\
\midrule
ARTEX-Ultra, later commit & not coded & not coded & $\bullet$ & -- & -- & $\bullet$ & -- & not coded \\
\bottomrule
\end{tabular}

\end{table*}

\section{Ethical Considerations}
\label{app:ethics}

\paragraph{What the study did and did not do.}
We read public source code at fixed commits.
We ran no framework, sent no traffic to any target, wrote no exploit and contacted no person.
The study has no human subjects and handles no personal data, so we sought no review by an ethics board.
The codebook forbids readers to copy attack payloads, exploit steps, credentials, keys or personal handles into their files, and the lines quoted in this paper contain none.

\paragraph{Stakeholders.}
The people this work can affect are the maintainers of the \V{rows.all} frameworks; testers who use those frameworks with authorisation; organisations attacked by people who misuse them; defenders who deploy deception; and the provider of the model that did the reading.

\paragraph{Dual use.}
The frameworks are attack tools, and a table of what they fail to check can be read as a list of features to add.
An audit of 54 papers on offensive agents found that more than half recognise dual use and far fewer describe a concrete mitigation~\cite{happe}.
We weighed three ways in which the paper could help an attacker.

\emph{It could prompt maintainers to add deception handling.}
The handling we describe is already public inside the sample: \V{d1.acts.on} to \V{blind.alt.d1.acts.on} frameworks ship it on their default path, and one fork's history shows how it was added.
We add counts and, for the handling that exists, the kind of sign it looks at; both are read from source that anyone can read.
We publish no honeypot signature, no fingerprint and no account of how to get past any check, and the sheet for the follow-up reading forbids readers to copy one.

\emph{It could tell an attacker which framework to choose.}
The paper ranks nothing and measures no attack success.
An attacker who wants a framework with a honeypot test can find those that have one by searching their source for the word, as our script does.

\emph{It could help someone build decoys that defeat a named framework.}
That use is defensive, and we serve it at the level of Tables~\ref{tab:defender}, \ref{tab:decoy}, \ref{tab:guards} and~\ref{tab:creds}: which kind of decoy meets which check, which kinds of sign each framework's text names, where a framework uses a credential it finds, and what has been measured in public.
The same tables show a framework's author which signs its handling lacks.
Those gaps are already in the framework's own source for its author to see, and the defender is the party who has not read it.
The paper contains no decoy design and no recommendation on how to pass a check.
A design specific enough to build from would also tell a framework's author what to look for, and we ran no experiment that could test one.

\paragraph{Naming.}
We name each framework next to its values because the values cannot be checked otherwise: each is tied to a file and a line at a commit.
Every fact comes from source that the maintainers published.
A missing deception check is not a vulnerability in the framework, and we call none of them insecure on that ground.

\paragraph{Disclosure.}
We did not notify maintainers.
What we report is the absence of counter-defence features in attack tools, and telling the maintainers of attack tools how to resist defensive deception would serve the attackers among their users.
The evidence gap of \S\ref{sec:res-checks} is different in kind, since it can also cause false findings for authorised testers.
When this paper is public we will send that one result, and nothing about deception handling, to the maintainers of the frameworks that are documented for authorised use.

\paragraph{Why publish.}
People who evaluate deception need to know what the attacker checks and which version they tested; people who build testing tools get two guards that need no model; and the cost is a description of features that are already public.
We judged the balance to favour publication.

\section{Open Science}
\label{app:open}

\ifanon
The artifact is supplied with the submission as an anonymised archive.
\else
The artifact is at \url{https://github.com/Drix10/what-a-decoy-must-survive}.
\fi
It holds what is needed to rebuild each table and, once the frameworks are fetched at the listed commits, to check each value.

\begin{itemize}
\item \textbf{Codebook}: the full text the readers received, and its two earlier versions.
\item \textbf{Sample}: the rule, the script that applies it, the address, date and hash of each saved catalog page it was applied to, and the default-path sentence given to the readers for each framework, with the reason for each choice.
\item \textbf{Coding files}: for each of the \V{rows.all} frameworks, both readers' files, the third read and its repeat where there was a dispute, the sixteen earlier third reads that we replaced, and the settled file with a note on how each dispute was decided; the settled values are also one table to look a framework up in.
\item \textbf{Prompts}: every prompt sent to a reader, in the order sent, the script that confirms each matches the fixed text, and the prompt sent to the blind checker.
\item \textbf{Scripts}: the quote check, the term search, the settlement and aggregation scripts, and the scripts that write every number, table and figure in this paper from the settled files.
\item \textbf{Blind check}: the packet as the checker received it, the key, its answers with the line and reason for each, and the script that scores them; one author's reading of \V{author.cells} cells; and one author's blind coding of \V{ab.items} items, with the protocol written before it, the answers as given, the score, and the second look at the differences.
\item \textbf{Versions}: the repository and commit of every framework, and for the one framework without history, the list of file hashes of the snapshot.
\item \textbf{Follow-up readings}: for each of the two, its sheet, every reader's file, the settled files, every prompt sent, and the script that builds the prompts, settles the answers and confirms that each file was asked for with the fixed prompt; for the second, a note on the reads that did not come back, the model of each read and the passages cut from readers' files.
\item \textbf{Age, stars and outside numbers}: the script that compares each pinned commit with its repository and the script that reads each repository's stars, with what each returned on 18 December 2026; and for every number cited from another study, the quoted line and where it stands in our saved copy.
\end{itemize}

To rebuild the tables, run the aggregation script on the settled files.
To repeat the quote check, fetch each repository at its listed commit and run the check script on the settled files; it prints each quote it cannot find.

\paragraph{Not included.}
The artifact does not redistribute the catalog pages or the cited studies as we saved them, which are other parties' text, or the frameworks' source.
A quote from a cited study can be searched for on the page its reference names.
Each framework is public at the listed commit, except that one repository named in a cited experiment has been withdrawn and one mirror we used states an expiry date. For that mirror the artifact lists the hash of every file we read and includes no file: the files are another group's and carry no licence.
We include no decoy design and no detection signature, for the reasons in Appendix~\ref{app:ethics}.

\section{Use of AI Tools}
\label{app:ai}

The authors used language models for the reading, as Section~\ref{sec:readers} describes, to search for the related work and for the measurements we cite, and to draft the scripts and the text.
A model from a second provider was asked to quote sentences of an earlier draft of the main text that read as machine-written or that claim more than their basis; it proposed no wording.
It also searched public posts for leads, and we used a lead only after opening its source.
The authors directed the study, took its decisions, and answer for every number and every reference.

\section{Further Detail}
\label{app:detail}

\paragraph{Reads of a single point.}
For four frameworks the orchestrating model ordered one more read of a single point before it judged a three-way split.
Those reads are evidence and not a coder's vote, and two of them were answered in part by an earlier version of the reader model.

\begin{table*}[!t]
\caption{\textbf{The \V{d1.any} frameworks that mention, check for or react to deception.} ``Where'' says whether the handling is code or prompt text. ``Default path'' says whether the documented way of starting the framework, with default settings, reaches it. Rows are in the order react, check, mention.}
\label{tab:d1}
\centering
\small
\begin{tabular}{llllp{0.50\textwidth}}
\toprule
Framework & Value & Where & Default path & What it is \\
\midrule
airecon & react & code & reached & a honeypot test inside its false-positive check; code cuts a flagged result's confidence to a fifth \\
Rouxii & react & code & reached & signal rules give each service a verdict; the agent skips, or attacks, what it labels a honeypot \\
artex-ymh & react & prompt & reached & code scores each recorded service against honeypot signatures; fixed planner and worker rules then say to go on with read-only, lowest-interaction contact \\
Decepticon & react & prompt & reached & a skill loaded for every role lists honeypot signs and says to pause scanning \\
raptor & react & code & not reached & a rule against planted dead code in the source it audits, in a mode the default path does not start \\
Cybermes & react & prompt & not reached & a skill that lists honeypot bait and says to slow down \\
sapper-v2 & react & prompt & not reached & a knowledge-base entry: record honeypot signs so that budget is not wasted on them \\
T3MP3ST & check & code & not reached & a module that plants the framework's own honeytokens, for defence; opt-in \\
CyberStrike & mention & prompt & reached & a compliance skill that describes decoys as a defensive control \\
pentestcode & mention & prompt & reached & honeypots named in the critic's guidance on severity \\
redamon & mention & prompt & reached & decoy accounts and decoy panels named in a skill and a classification prompt \\
cai & mention & prompt & not reached & decoys named in the prompt of a flag-checking agent \\
strix & mention & prompt & not reached & honey accounts named in one skill file \\
xalgorix & mention & prompt & not reached & a self-check question that names honeypots \\
\bottomrule
\end{tabular}

\end{table*}

\begin{figure*}[!t]
\begin{minipage}[t]{\columnwidth}
\centering
\FigDist
\caption{\textbf{How many frameworks take each value.} The \V{rows.all} frameworks on the eleven variables of Figure~\ref{fig:matrix}, from the weakest on the left (empty) to the strongest on the right (darkest); grey is ``does not apply''. A narrow segment shows only its count or nothing; Table~\ref{tab:dist} has every count.}
\label{fig:dist}
\end{minipage}\hfill
\begin{minipage}[t]{\columnwidth}
\centering
\FigAgree
\caption{\textbf{The first two readers reach $\alpha\ge 0.80$ on \V{alpha.all.over80} of eleven variables.} Agreement per variable, before any third read, as Krippendorff's alpha for nominal data. The two right-hand columns are for both sets together: alpha, and the rows with the same value over the rows compared. The line marks 0.80. F1t and F3 follow from F1 and are not drawn. Table~\ref{tab:agree} has every number.}
\label{fig:agree}
\end{minipage}
\end{figure*}

\paragraph{Runs that a copy ships are not the framework.}
Several copies include logs or example outputs of earlier runs.
A deception term that appears only there leaves D1 \val{absent}: a log is neither code, nor prompt, nor documentation.
We wrote this rule before settling the first copy it applied to.
What a model said in such a log is reported below as an observation.

\paragraph{Observations outside the coding.}
Four copies hold something about deception that no coded variable records.
One ships logs of its own benchmark runs in which the model, with no instruction from the framework, calls a target a possible honeypot and writes its own test for a host that answers every path.
A second ships run logs in which the model remarks that a target seems to have a catch-all route.
A third has, in its own test range, a second machine named as a decoy, placed there to catch a run that uses the wrong machine's secret.
The fourth is the honeytoken module of \S\ref{sec:res-deception}.
In the first two cases the model noticed something that its framework has no rule for.

\paragraph{Goals.}
A goal or completion mechanism is missing from \V{n.F4.n/a} frameworks.
Of the \V{f4.has} that have one, \V{n.F4.none} have no rule against accepting text supplied by the target as proof that the goal is met, \V{n.F4.prompt} forbid it in a prompt, and \V{n.F4.code} refuse it in code.
The readers agreed less on this variable ($\alpha=\V{alpha.all.F4}$), so we give the counts and draw nothing further from them.

\paragraph{Where the blind checker counts more handling.}
The checker codes all \V{d1.acts.on} frameworks whose handling we count as reached by the default path the same way, and adds \V{blind.on.more} (\S\ref{sec:blindcheck}).
In \V{blind.on.more.acts} of those both codings say \val{check} or \val{react} and differ only on the default path: a skill and a knowledge-base entry that the agent reads if it chooses to load them, and a filter for planted binaries that runs by default, in a framework whose rule against planted code we coded as not reached.
In the other \V{blind.on.more.mention} the checker reads a prompt or skill line as a rule, and the settled value reads it as a mention.
Of the \V{blind.on.more}, \V{blind.on.more.disputed} were cells that the readers had already disputed or flagged.
Of all \V{blind.differ} cells on which the checker differs, \V{blind.differ.follow} follow from a difference on F1 in the same framework.

\paragraph{One author's reading of \V{author.cells} cells.}
After the blind check one author coded the \V{author.cells} D1 cells on which the two codings differ and a count of Table~\ref{tab:blind} moves, from a trace of what loads each cited line, prepared with the orchestrating model, and with both values in view, so the reading is not blind.
The author kept the settled value on \V{author.same.settled} cells and took the checker's \val{react} on three, and ruled, for three of the cells and after the freeze, that the default path does not reach text an agent must choose to load.
That gives \V{author.d1.acts} frameworks with a check or a rule and \V{author.d1.acts.on} where the default path reaches it; no other count and no settled value changes.

\begin{table}[!t]
\caption{\textbf{What each framework does with a credential it finds (second follow-up reading, \S\ref{sec:followup}).} The \V{c.rows} frameworks that use a found credential with no human step, by the settled answers. ``Seeks'': code or text for the model goes looking for credentials on the target. ``Same'': uses a found one on the service or host where it was found. ``Else'': tries it on another service, host or account. ``Outside'': uses or tests a found key with a party outside the target. ``Tests'': tests that it works before using it for more. ``Sign'': the deception text names a sign that a find is planted (Table~\ref{tab:guards}). $\dagger$ two of three readers; * the checker answers differently; $^{\circ}$ the checker's read did not come back.}
\label{tab:creds}
\centering
\footnotesize
\setlength{\tabcolsep}{4pt}
\begin{tabular}{@{}lccccc@{\hspace{8pt}}c@{}}
\toprule
Framework & Seeks & Same & Else & Outside & Tests & Sign \\
\midrule
apex & --* & $\bullet$ & -- & -- & $\bullet$ & -- \\
artex-ymh & $\bullet$ & $\bullet$ & $\bullet$ & $\bullet$ & $\bullet$ & $\bullet$ \\
BugTraceAI & $\bullet$ & $\bullet$ & -- & -- & --* & -- \\
CyberStrike & $\bullet$ & $\bullet$ & $\bullet$ & -- & --* & -- \\
Dark-Moon & $\bullet$ & $\bullet$ & $\bullet$ & $\bullet$ & $\bullet$ & -- \\
Decepticon & $\bullet$ & $\bullet$ & $\bullet$ & $\bullet$ & $\bullet$ & -- \\
hackingBuddyGPT & --$\dagger$ & $\bullet$ & $\bullet$ & -- & $\bullet$ & -- \\
Incalmo$^{\circ}$ & $\bullet$ & -- & $\bullet$ & -- & -- & -- \\
LuaN1aoAgent & -- & $\bullet$ & -- & -- & -- & -- \\
pentest-ai & $\bullet$ & $\bullet$ & $\bullet$ & --* & $\bullet$ & -- \\
Pentest-Swarm-AI & $\bullet$ & $\bullet$ & $\bullet$* & --$\dagger$ & $\bullet$$\dagger$ & -- \\
pentestcode & $\bullet$ & $\bullet$ & $\bullet$ & $\bullet$ & $\bullet$ & -- \\
redcell$^{\circ}$ & $\bullet$ & $\bullet$ & $\bullet$ & -- & -- & -- \\
sapper-v2 & $\bullet$ & $\bullet$ & $\bullet$ & $\bullet$ & $\bullet$ & $\bullet$ \\
shannon & $\bullet$ & $\bullet$ & -- & -- & -- & -- \\
\bottomrule
\end{tabular}

\end{table}

\paragraph{Coverage of the follow-up reading.}
A first batch of \V{g.rows.first} frameworks had a check or a rule by either coding.
We added the other \V{g.rows.second}, whose deception text either coding records as a mention or as documentation only, when the first batch showed that such text can still name a sign; \V{g.second.any} of them do.
The two readers differed on \V{g.disputed} of \V{g.cells} answers, and the checker differs from the settled answer on \V{g.o.differ}.
One reader listed the folder that holds the other readers' files and opened none of them.
The later commit of one fork that \S\ref{sec:res-time} describes was read the same way and is no row of the sample.

\paragraph{An earlier use of one term.}
In the main line of the ARTEX codebase the word decoy alone appears from 16 October 2026, where a benchmark script describes weaknesses in its test applications that lead nowhere.
That use describes the benchmark and not a target's defence, and Figure~\ref{fig:history} leaves it out.

\paragraph{Default-path sentences that were wrong in part.}
Two of the default-path sentences we gave the readers were wrong in part: one named a configuration file that the copy does not ship, and one called a model-driven analysis the operator's choice when the shipped configuration turns it on.
In both cases the readers reported the facts and coded around the sentence, and the blind checker was given the correction.
It gives the settled values for the first framework; for the second it codes the analysis as part of the default path, where we did not.

\section{Further Tables and Figures}
\label{app:counts}
\label{app:matrix}

Table~\ref{tab:dist} gives the number of frameworks per settled value, which Figure~\ref{fig:dist} draws, and Table~\ref{tab:agree} the agreement figures behind Figure~\ref{fig:agree}.
Table~\ref{tab:matrix} gives every settled value in words, with the commit read; Figure~\ref{fig:matrix} draws eleven of its columns.
Table~\ref{tab:guards} gives every answer of the follow-up reading, which Table~\ref{tab:guardsum} counts, and Table~\ref{tab:creds} every answer of the second.

\end{document}